# Exact and approximate Riemann solvers for variable-density incompressible flows based on entropically damped artificial compressibility

Jaeyoung Jung[1,*] & Marco Giometto[1]

[1]Department of Civil Engineering and Engineering Mechanics, Columbia University, New York, NY 10027

**Abstract.** This paper presents Riemann solvers for a pseudo-compressibility formulation of the variable-density incompressible Navier–Stokes equations. The entropically damped artificial compressibility (EDAC) model is employed to approximate the incompressibility constraint while enabling fully explicit simulations. Moreover, by adopting a conservative EDAC formulation, the present study leverages Riemann-solver theory to construct robust and accurate numerical fluxes. An exact Godunov flux is derived from the analytical solution of the Riemann problem, and several approximate solvers are introduced. High-order accuracy is obtained using an alternative WENO finite-difference scheme, and a positivity-preserving limiter is implemented to prevent the density from becoming negative. Through a series of benchmark tests—smooth convergence studies, Riemann problems, Kovasznay flow, Rayleigh–Taylor instability, dam-break flow, standing surface waves, and droplet splash—the high-order accuracy, shock-capturing capability, and positivity-preserving property of the proposed method are evaluated. The computations include a Riemann problem at a density ratio of 800 and an air–water dam break at a density ratio of 1000. The exact solver further establishes an approximation strategy: the intermediate states of the computationally less expensive artificial-compressibility (AC) problem converge to their exact EDAC counterparts at integer orders in the Mach number for every wave configuration. Consequently, evaluating the EDAC flux at the closed-form AC intermediate state provides a computationally less expensive approximation to the exact Godunov flux. In the numerical tests considered, the resulting difference in the pressure solutions remains below 8% of the EG discretization error for $\mathrm{Ma} \lesssim 0.05$, increasing to approximately 21% at $\mathrm{Ma} = 0.1$. The analysis also quantifies the steady-state discrepancy retained by the EDAC formulation.

# 1. Introduction

The present study considers the variable-density incompressible Navier–Stokes equations,

$$
\begin{cases}
\dfrac{\partial u_j}{\partial x_j} = 0, \\
\dfrac{\partial \rho}{\partial t} + \dfrac{\partial (\rho u_j)}{\partial x_j} = 0, \\
\dfrac{\partial (\rho u_i)}{\partial t} + \dfrac{\partial (\rho u_i u_j)}{\partial x_j} = -\dfrac{\partial p}{\partial x_i} + \dfrac{\partial \tau_{ij}}{\partial x_j},
\end{cases}
\tag{1}
$$

where $i, j \in \{1,2,3\}$ denote the spatial coordinate indices (Einstein summation is assumed over repeated indices), $\rho$ is the density, $u_i$ is the velocity component in the $x_i$-direction, $p$ is the pressure, and $\tau_{ij}$ denotes the viscous stress tensor. Eq. (1) provides a fundamental framework for describing flows in which density variations play a dynamically significant role. When density variations significantly influence flow inertia, the Boussinesq approximation [1,2] breaks down, and variable-density incompressible Navier–Stokes equations (1) are preferred (e.g., [3–5]). This formulation (1) remains a classical and extensively developed framework for modeling multiphase and free-surface flows [6–8].

In Eq. (1), the enforcement of the incompressibility constraint relies on solving the variable-coefficient pressure Poisson equation [9,10]:

$$
\frac{\partial}{\partial x_i} \left( \frac{1}{\rho} \frac{\partial p}{\partial x_i} \right) = s \tag{2}
$$

where $s$ collects the divergence of all non-pressure contributions in the momentum equation and ensures that the updated velocity field is divergence-free. Note that the inverse density appears as a coefficient in the Poisson operator, giving rise to an elliptic problem with spatially varying coefficients. This substantially increases the computational cost of solving Eq. (2) numerically. The difficulty becomes even more pronounced in multiphase flows, where density can exhibit discontinuities across material interfaces, leading to an elliptic equation with discontinuous coefficients [11], which, in principle, requires enforcing appropriate jump conditions along the density discontinuity. Additionally, due to the inherently nonlocal nature of the pressure field, the Poisson solver often limits parallel scalability, particularly on distributed-memory architectures.

As an alternative to Poisson-based formulations, pseudo-compressibility methods eliminate the need for solving an elliptic equation at each time step by introducing an evolution equation for pressure [12–17]. These methods approximate incompressibility in a hyperbolic or parabolic–hyperbolic manner, thereby avoiding the computational challenges associated with elliptic solvers, improving scalability in distributed systems, and facilitating the treatment of complex density fields. Once hyperbolicity is restored in the pressure equation, discontinuities can be handled robustly using a Riemann-solver [18–24].

The most classical pseudo-compressible model is the artificial compressibility (AC) method of Chorin [12], which introduces a pseudo-time derivative of pressure. Numerous studies have extended the AC concept to variable-density incompressible flow models [20,25–27]. Among these, Bassi et al. [20] derived an explicit, exact Godunov flux by analytically solving the associated Riemann problem, and more recent work by [27] further generalized this formulation to develop well-balanced schemes applicable to free-surface flows. However, AC is inherently designed to obtain steady-state divergence-free solutions; thus, its extension to unsteady flows typically relies on dual-time stepping [28,29], wherein an inner iteration is performed at each physical time step until the divergence-free condition is restored.

More recently, Clausen [13] introduced an entropically damped artificial compressibility (EDAC) formulation by embedding thermodynamic relations into the compressible Navier–Stokes system. A key advantage of EDAC is that it can be used directly in physical time without the need for dual-time stepping. Since its introduction, EDAC-based numerical schemes have been the subject of active developments [30–37]; however, these efforts have largely focused on single-phase, constant-density flows, and extensions to variable-density incompressible flows have not yet been explored.

In this study, we develop an explicit pseudo-compressible solver for variable-density incompressible flows by leveraging the EDAC framework. Specifically, we construct a robust and accurate Godunov-flux-based formulation using Riemann-solver theory, thereby providing a fundamental building block that can be incorporated into finite-difference, finite-volume, or discontinuous Galerkin methods for Eq. (1). The exact Riemann solution serves not only to define the Godunov flux but also as a reference for evaluating computationally efficient, non-iterative approximate fluxes [21,23], enabling a systematic assessment of their accuracy and computational cost.

# 2. The governing equation

## 2.1. Pressure evolution equation for fluids

One important feature of variable-density incompressible flow modeling is that two distinct continuity equations are involved. The first arises from the incompressible flow constraint for a constant-density fluid, which enforces a solenoidal velocity field. The second is the mass conservation equation associated with the variable density. Among these, the role of the pressure-evolution equation is analogous to the former, as it approximately enforces the solenoidal velocity constraint by acting as a Lagrange multiplier. Accordingly, the derivation of the pressure-evolution equation should be identical to that for a constant-density pure fluid. In this section, we revisit the pressure-evolution equation discussed in [13,14,34,38]. The derivation starts from the continuity equation for a pure compressible fluid, which reads

$$\frac{d\rho}{dt} + \rho \frac{\partial u_j}{\partial x_j} = 0, \tag{3}$$

where $j \in \{1,2,3\}$ is the spatial index; $t$ denotes time; $x_j$ denotes the spatial coordinates; $\rho$ is the density; $u_j$ is the velocity component in the $x_j$-direction; and $d_t \equiv \partial_t + u_j \partial_{x_j}$ denotes the material derivative. The pressure of a pure fluid can be represented as a function of two intensive states such as density and entropy, i.e., $p = f(\rho, s)$. By introducing the total derivative of pressure as follows:

$$dp = \left(\frac{\partial p}{\partial \rho}\right)_s d\rho + \left(\frac{\partial p}{\partial s}\right)_\rho ds, \tag{4}$$

Eq. (3) can be rewritten as

$$\frac{dp}{dt} + \rho c_o^2 \frac{\partial u_j}{\partial x_j} = \left(\frac{\partial p}{\partial s}\right)_\rho \frac{ds}{dt}, \tag{5}$$

where $c_o \equiv \sqrt{(\partial p/\partial \rho)_s}$ denotes the speed of sound. The right-hand side of Eq. (5) represents the entropy production, which characterizes the intrinsic irreversibility of fluid processes. A precise representation of the entropy-production term is challenging. However, when Eq. (5) is employed within a pseudo-compressibility model, where $c_o$ is artificially reduced to achieve numerical efficiency, strict physical consistency of the entropy production term is not strictly required [38]. Indeed, within the pseudo-compressibility framework, the entropy production term mainly aims at supplying adequate numerical stabilization to the scheme [17,38]. The entropy production term is often modeled via a Laplacian operator, in which case Eq. (5) can be rewritten as

$$\frac{dp}{dt} + \rho c_o^2 \frac{\partial u_j}{\partial x_j} = \nu_p \frac{\partial^2 p}{\partial x_j \partial x_j}, \tag{6}$$

where $\nu_p$ represents the artificial pressure diffusivity, which serves as a free modeling parameter. As shown in [17,38], by introducing the barotropic equation of state of the form

$$p = p_o + p' = c_o^2(\rho_o + \rho'), \tag{7}$$

where the superscript prime represents the fluctuating component arising from the pseudo-compressible behavior of the fluid, and $p_o$ and $\rho_o$ represent the reference pressure and density, respectively, in the incompressible-flow regime, we can reformulate Eq. (6) into a conservative form as follows:

$$\frac{\partial p'}{\partial t} + \frac{\partial (p' u_j)}{\partial x_j} + \rho_o c_o^2 \frac{\partial u_j}{\partial x_j} = \nu_p \frac{\partial^2 p'}{\partial x_j \partial x_j}, \tag{8}$$

which corresponds to the modified version of the entropically damped artificial compressibility (EDAC) model proposed by Trojak [34]. By adopting this conservative formulation (8), we avoid having to implement dedicated treatments for non-conservative products and can fully exploit the theoretical framework of Riemann solvers [17,38].

## 2.2 Entropically-damped artificial compressibility model

Replacing the divergence-free constraint in Eq. (1) with Eq. (8), the EDAC model for variable-density incompressible flows can be rewritten as

$$\begin{cases} \dfrac{\partial p'}{\partial t} + \dfrac{\partial (p' u_j)}{\partial x_j} + c_o^2 \rho_o \dfrac{\partial u_j}{\partial x_j} = \nu_p \dfrac{\partial^2 p'}{\partial x_j \partial x_j}, \\ \dfrac{\partial \rho}{\partial t} + \dfrac{\partial (\rho u_j)}{\partial x_j} = 0, \\ \dfrac{\partial (\rho u_i)}{\partial t} + \dfrac{\partial (\rho u_i u_j)}{\partial x_j} + \dfrac{\partial p'}{\partial x_i} = \dfrac{\partial \tau_{ij}}{\partial x_j}. \end{cases} \tag{9}$$

For notational simplicity, the prime symbol on the pressure variable is omitted hereafter. For a Newtonian fluid, the viscous stress tensor is given by

$$\tau_{ij} = \mu (\frac{\partial u_i}{\partial x_j} + \frac{\partial u_j}{\partial x_i}) - \frac{2}{3} \mu \delta_{ij} \frac{\partial u_k}{\partial x_k}, \tag{10}$$

with $\mu$ denoting the dynamic viscosity and $\delta_{ij}$ the Kronecker delta. The Eq. (9) consists of hyperbolic and parabolic terms. To ensure the robustness and accuracy of the numerical framework, it is essential to design discretization strategies that account for the distinct mathematical properties of each term in the governing equations. In this work, the hyperbolic subsystem is handled by a high-order Riemann solver, whereas the parabolic component is approximated using a high-order centered discretization that remains robust in the presence of discontinuities.

## 2.3 Eigen-structure of the hyperbolic subsystem

In the implementation of finite-volume, discontinuous Galerkin, and conservative finite-difference methods for convection-dominated problems, the appropriate construction of numerical fluxes for the hyperbolic subsystem is essential. A conservative spatial discretization represents the evolution of the discrete solution through fluxes across cell or element interfaces, consistent with the control-volume balance embodied in the Reynolds transport theorem. The central numerical task is therefore the evaluation of an appropriate numerical flux at each interface, which locally reduces to a one-dimensional Riemann problem in the direction normal to the interface. Owing to the rotational invariance of the hyperbolic subsystem, the same eigenstructure and Riemann-solver algorithm apply in all coordinate directions through the corresponding permutation of the velocity components $u$, $v$, and $w$. For simplicity, we consider the $x$-split hyperbolic part of Eq. (9), given by:

$$
\begin{cases}
\dfrac{\partial p}{\partial t} + \dfrac{\partial (pu + \rho_o c_o^2 u)}{\partial x} = 0, \\
\dfrac{\partial \rho}{\partial t} + \dfrac{\partial (\rho u)}{\partial x} = 0, \\
\dfrac{\partial (\rho u)}{\partial t} + \dfrac{\partial (\rho u u + p)}{\partial x} = 0, \\
\dfrac{\partial (\rho \theta)}{\partial t} + \dfrac{\partial (\rho \theta u)}{\partial x} = 0,
\end{cases}
\tag{11}
$$

where $u$ denotes the interface-normal velocity and $\theta \in \{v, w\}$ represents a tangential velocity component that is passively advected and is hereafter referred to as a passive scalar. Within a finite-difference framework, the extension of Eq. (11) to multiple spatial dimensions is straightforward through a dimension-by-dimension approach; hence, a reliable numerical method for Eq. (11) forms an essential building block of the full multidimensional scheme [39,40].

The conservative form of Eq. (11) can be written as

$$\frac{\partial \mathbf{u}}{\partial t} + \frac{\partial \mathbf{f}}{\partial x} = \mathbf{s}, \tag{12}$$

where

$$\mathbf{u} = \begin{pmatrix} p \\ \rho \\ \rho u \\ \rho \theta \end{pmatrix}, \mathbf{f} = \begin{pmatrix} pu + \rho_o c_o^2 u \\ \rho u \\ \rho u u + p \\ \rho \theta u \end{pmatrix}, \mathbf{s} = \begin{pmatrix} 0 \\ 0 \\ 0 \\ 0 \end{pmatrix} \tag{13}$$

The corresponding quasi-linear form becomes

$$\frac{\partial \mathbf{u}}{\partial t} + \mathbf{A}_x \frac{\partial \mathbf{u}}{\partial x} = \mathbf{0} \tag{14}$$

where $\mathbf{A}_x$ is the Jacobian matrix, given by

$$\mathbf{A}_x = \begin{pmatrix} u & -u\alpha^2 & \alpha^2 & 0 \\ 0 & 0 & 1 & 0 \\ 1 & -u^2 & 2u & 0 \\ 0 & -\theta u & \theta & u \end{pmatrix}. \tag{15}$$

where $\alpha \equiv \sqrt{(p + \rho_o c_o^2)/\rho}$. The right eigen-vectors of $\mathbf{A}_x$ can be obtained as

$$\mathbf{r}_1 = \begin{pmatrix} \alpha^2 \\ 1 \\ \lambda_1 \\ \theta \end{pmatrix}, \mathbf{r}_2 = \begin{pmatrix} 0 \\ 1 \\ u \\ 0 \end{pmatrix}, \mathbf{r}_3 = \begin{pmatrix} 0 \\ 0 \\ 0 \\ 1 \end{pmatrix}, \mathbf{r}_4 = \begin{pmatrix} \alpha^2 \\ 1 \\ \lambda_4 \\ \theta \end{pmatrix}, \tag{16}$$

associated with eigenvalues

$$\lambda_1 = u + \alpha, \lambda_2 = u, \lambda_3 = u, \lambda_4 = u - \alpha, \tag{17}$$

respectively. Of these, the characteristic fields associated with $\lambda_1$ and $\lambda_4$ are genuinely nonlinear, and therefore support both shock and rarefaction waves. In contrast, the fields corresponding to $\lambda_2$ and $\lambda_3$ are linearly degenerate, giving rise to contact discontinuities in the density and the passive variables.

*Remark.* The pressure-advection term renders the outer characteristic fields genuinely nonlinear. Differentiating $\lambda_1$ and $\lambda_4$ with respect to the conservative variables and contracting with the corresponding eigenvectors gives

$$\nabla_{\mathbf{u}} \lambda_1 \cdot \mathbf{r}_1 = \frac{\alpha}{\rho}, \qquad \nabla_{\mathbf{u}} \lambda_4 \cdot \mathbf{r}_4 = -\frac{\alpha}{\rho} \tag{18}$$

which are nonzero wherever $\alpha > 0$. In contrast, for the artificial-compressibility (AC) system, in which the pressure equation does not contain $\partial(pu)/\partial x$ , the corresponding outer eigenvalues are $\lambda_{1,4}^{AC} = \frac{1}{2}\left(u \pm \sqrt{u^2 + 4\rho_o c_o^2/\rho}\right)$, and their directional derivatives along the associated eigenvectors vanish. The outer fields of the AC system are therefore linearly degenerate. Consequently, the head and tail of each rarefaction propagate at the same speed, and the intermediate state admits a closed-form expression independent of the compressive or expansive character of the acoustic waves [20]. Although the pressure-advection term is $O(\mathrm{Ma}^2)$ in magnitude, as quantified in Sect. 4.3, its inclusion changes the characteristic structure of the system from linearly degenerate to genuinely nonlinear. Accordingly, the exact EDAC Riemann solver of Sect. 3.2 requires an iterative determination of the intermediate state, whereas the corresponding AC solution is available in closed form. The admissible wave structure for incompressible and weakly compressible flows is illustrated in Fig. 1.

To ensure the physically admissible wave structure, we require $\alpha > 0$, which, for $\rho > 0$, is equivalent to $p + \rho_o c_o^2 > 0$.

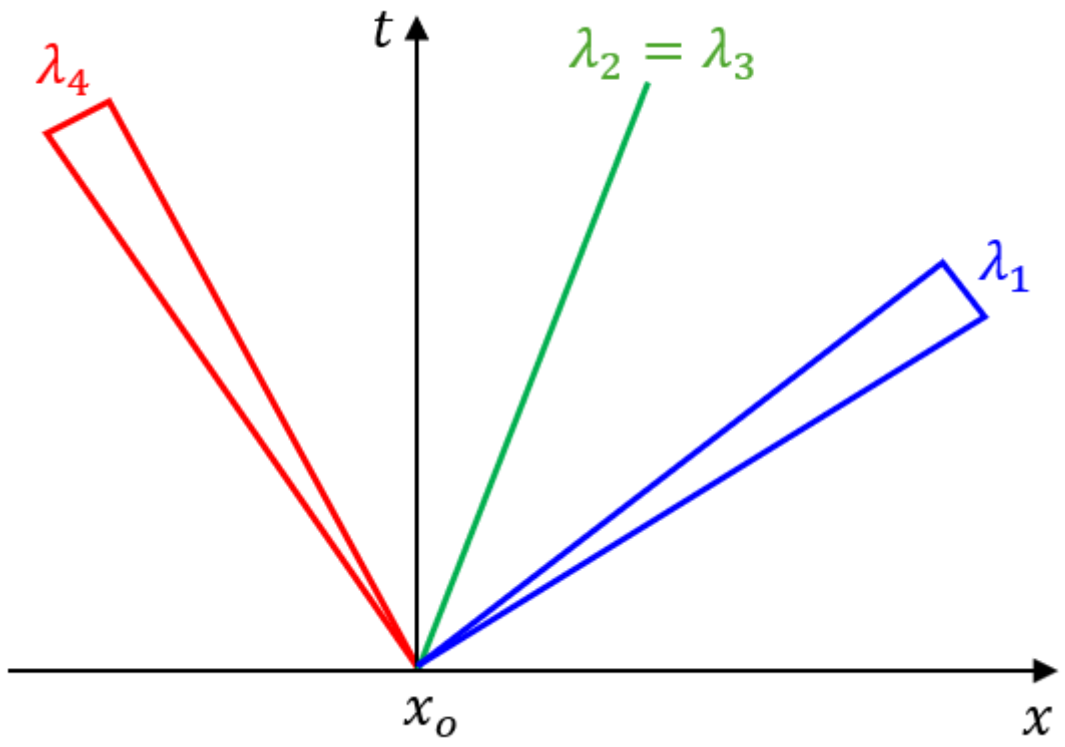

**Figure 1.** Characteristic structure of the $x$-split hyperbolic subsystem, Eq. (11). The outer fields are genuinely nonlinear and admit shocks and rarefactions, whereas the two inner fields are linearly degenerate, with characteristic speed $u$, and carry contact discontinuities in $\rho$ and $\theta$.

# 3. Numerical implementations

## 3.1. Riemann problem of the hyperbolic subsystem

Here, we investigate the Riemann problem as a key element in constructing the EDAC-based Godunov flux. The Riemann problem is defined by the piece-wise constant initial condition

$$\mathbf{u}(t = 0, x) = \begin{cases} \mathbf{u}^L & x < x_o, \\ \mathbf{u}^R & x > x_o, \end{cases} \tag{19}$$

where $\mathbf{u}^L$ and $\mathbf{u}^R$ are left- and right-side states, respectively, and $x_o$ represents the location of the initial discontinuity. Without loss of generality, we set $x_o = 0$ hereafter. The solution to the Riemann problem in the hyperbolic system is composed of elementary waves. Since the ordering of these waves is fixed, as illustrated in Fig. 2, obtaining the complete Riemann solution requires determining the elementary wave associated with each characteristic field.

Firstly, in the genuinely nonlinear field associated to $\lambda_k$ where $k \in \{1,4\}$, rarefaction and shock can appear. Of these, the $k$-rarefaction can be obtained by the generalized Riemann invariant relation [41] as follows:

$$\frac{dp}{\alpha^2} = \frac{d\rho}{1} = \frac{d\rho u}{\lambda_k} = \frac{d\rho\theta}{\theta}. \tag{20}$$

Algebraic manipulation of Eq. (20) yields the Riemann invariants along the rarefaction as follows: $\alpha = const.$, $u \mp \alpha\log(\rho) = const.$, $\theta = const.$, where – and + correspond to 1- and 4 rarefactions, respectively. Thus, the relations of rarefactions can be defined as follows:

$$\mathbf{u}^{R*} = R_1(\mathbf{u}^R, p^{R*}) = \{\mathbf{u}|\ \alpha(\mathbf{u}) = \alpha(\mathbf{u}^R), \beta^-(\mathbf{u}) = \beta^-(\mathbf{u}^R), \theta = \theta^R\} \tag{21}$$

and

$$\mathbf{u}^{L*} = R_4(\mathbf{u}^L, p^{L*}) = \{\mathbf{u}|\ \alpha(\mathbf{u}) = \alpha(\mathbf{u}^L), \beta^+(\mathbf{u}) = \beta^+(\mathbf{u}^L), \theta = \theta^L\}, \tag{22}$$

where $\mathbf{u}^L$ and $\mathbf{u}^R$ are the given states of the Riemann problem (19), $R$ stands for the rarefaction and $\beta^{\pm}(\mathbf{u}) = u \pm \alpha\log(\rho)$. The shock can be obtained by the Rankine-Hugoniot relation as follows:

$$\begin{cases} \sigma[p] = [pu + \rho_o c_o^2 u], \\ \sigma[\rho] = [\rho u], \\ \sigma[\rho u] = [\rho uu + p], \\ \sigma[\rho\theta] = [\rho\theta u], \end{cases} \tag{23}$$

where $[\cdot]$ denotes the jump operator, defined for an arbitrary quantity $f$ as $[f] = f^+ - f^-$ with $f^{\pm}$ representing the values immediately to the right and left of the shock, respectively. From the second equation of Eq. (23), we have

$$m \equiv \rho(u - \sigma) = const. \tag{24}$$

Moreover, from the first and second equations in Eq. (23), we obtain

$$\alpha = const. \tag{25}$$

Lastly, from the algebraic manipulation, the right-hand side of third equation in Eq. (23) can be written as

$$[\rho uu + p] = [\rho(u-\sigma)^2 + 2\rho(u-\sigma)\sigma + \rho\sigma^2 + p], \tag{26}$$

in which, $[2\rho(u-\sigma)\sigma] = 0$ due to the Eq. (24) and the third term $[\rho\sigma^2]$ is canceled out with the left-hand side term as $\sigma[\rho u] = \sigma^2[\rho]$ by the second equation of Eq. (23). Thus, third equation in Eq. (23) reduces into

$$[\rho(u-\sigma)^2 + p] = 0. \tag{27}$$

From Eq. (25), we have

$$p = \alpha^2\rho - \rho_o c_o^2. \tag{28}$$

Substituting Eq. (28) into Eq. (27) provides

$$\xi \equiv \alpha^2\rho + \frac{m^2}{\rho} = const. \tag{29}$$

which can be reduced into

$$m^2 = \alpha^2\rho^+\rho^-, \tag{30}$$

when $\rho^+ \neq \rho^-$. From Eqs. (24) and (30), we have the shock speed as follows:

$$\sigma^{\pm} = u^- \pm \alpha^-\sqrt{\frac{\rho^+}{\rho^-}} = u^+ \pm \alpha^+\sqrt{\frac{\rho^-}{\rho^+}}. \tag{31}$$

From the Lax-entropy condition, the speeds of 1- and 4-shocks read

$$\sigma_1 = u^R + \alpha^R\sqrt{\frac{\rho^{R*}}{\rho^R}} = u^{R*} + \alpha^{R*}\sqrt{\frac{\rho^R}{\rho^{R*}}}, \tag{32}$$

and

$$\sigma_4 = u^L - \alpha^L \sqrt{\frac{\rho^{L*}}{\rho^L}} = u^{L*} - \alpha^{L*} \sqrt{\frac{\rho^L}{\rho^{L*}}}, \tag{33}$$

Respectively, where $\alpha^m = \alpha(\mathbf{u}^m)$ with $m \in \{L, R, L^*, R^*\}$. Moreover, the fourth equation in Eq. (23) can be re-written as $0 = [\rho\theta(u - \sigma)] = m[\theta]$, from which it follows that the passive variable $\theta$ remains invariant across the shock (i.e., $\theta = const.$). From Eqs. (24),(25), and (29), we can define the shock relation as follows:

$$\mathbf{u}^{R*} = S_1(\mathbf{u}^R, p^{R*}) = \{\mathbf{u} | \alpha(\mathbf{u}) = \alpha(\mathbf{u}^R), m(\mathbf{u}) = m(\mathbf{u}^R), \xi(\mathbf{u}) = \xi(\mathbf{u}^R), \theta = \theta^R\}, \tag{34}$$

and

$$\mathbf{u}^{L*} = S_4(\mathbf{u}^L, p^{L*}) = \{\mathbf{u} | \alpha(\mathbf{u}) = \alpha(\mathbf{u}^L), m(\mathbf{u}) = m(\mathbf{u}^L), \xi(\mathbf{u}) = \xi(\mathbf{u}^L), \theta = \theta^L\}. \tag{35}$$

Through the entropy condition, one can confirm that the pressure increases across a shock and decreases across a rarefaction. This property enables us to define the elementary waves in the genuinely nonlinear characteristic fields as follows:

$$\mathbf{u}^{R*} = GN_1(\mathbf{u}^R, p^{R*}) = \begin{cases} S_1(\mathbf{u}^R, p^{R*}) & \text{for } p^{R*} > p^R, \\ \mathbf{u}^{R*} = \mathbf{u}^R & \text{for } p^{R*} = p^R, \\ R_1(\mathbf{u}^R, p^{R*}) & \text{for } p^{R*} < p^R. \end{cases} \tag{36}$$

and

$$\mathbf{u}^{L*} = GN_4(\mathbf{u}^L, p^{L*}) = \begin{cases} S_4(\mathbf{u}^L, p^{L*}) & \text{for } p^{L*} > p^L, \\ \mathbf{u}^{L*} = \mathbf{u}^L & \text{for } p^{L*} = p^L, \\ R_4(\mathbf{u}^L, p^{L*}) & \text{for } p^{L*} < p^L. \end{cases} \tag{37}$$

Secondly, the contact discontinuities can be obtained by the generalized Riemann invariant relations as follows:

$$\frac{dp}{0} = \frac{d\rho}{1} = \frac{d\rho u}{u} = \frac{d\rho\theta}{0}, \tag{38}$$

and

$$\frac{dp}{0} = \frac{d\rho}{0} = \frac{d\rho u}{0} = \frac{d\rho\theta}{1}, \tag{39}$$

respectively, for the contact discontinuities associated to $\lambda_2$ and $\lambda_3$. From Eqs. (38) and (39), it follows that $p = const.$, $u = const.$, and $\rho\theta = const.$ across the 2-contact discontinuity ($CD_2$), whereas $p = const.$, $\rho = const.$, and $u = const.$ across the 3-contact discontinuity ($CD_3$). Since $CD_2$ and $CD_3$ propagate with the same wave speed, i.e., $\lambda_2 = \lambda_3 = u$, these two waves are resonant. However, the intermediate state between $CD_2$ and $CD_3$ is not required for constructing the Godunov flux. Therefore, these two contact discontinuities can be merged and treated as a single composite contact discontinuity, defined as follows:

$$CD_{2,3}(\mathbf{u}^{L*}, \mathbf{u}^{R*}) = \left\{ \mathbf{u} | \; p = p^{L*} = p^{R*}; u = u^{L*} = u^{R*}; (\rho, \theta) = \begin{cases} (\rho^{L*}, \theta^{L*}) & \text{for } x < ut, \\ (\rho^{R*}, \theta^{R*}) & \text{for } x > ut, \end{cases} \right\}. \tag{40}$$

Then, the wave configuration becomes

$$GN_4 \circ CD_{2,3} \circ GN_1. \tag{41}$$

From Eqs. (36), (37), (40), and (41), we can obtain the exact solution to Riemann problem (19). For notation, we follow the standard $k$-wave terminology, where the $k$-wave refers to the wave associated to the $k$-th eigenvalue.

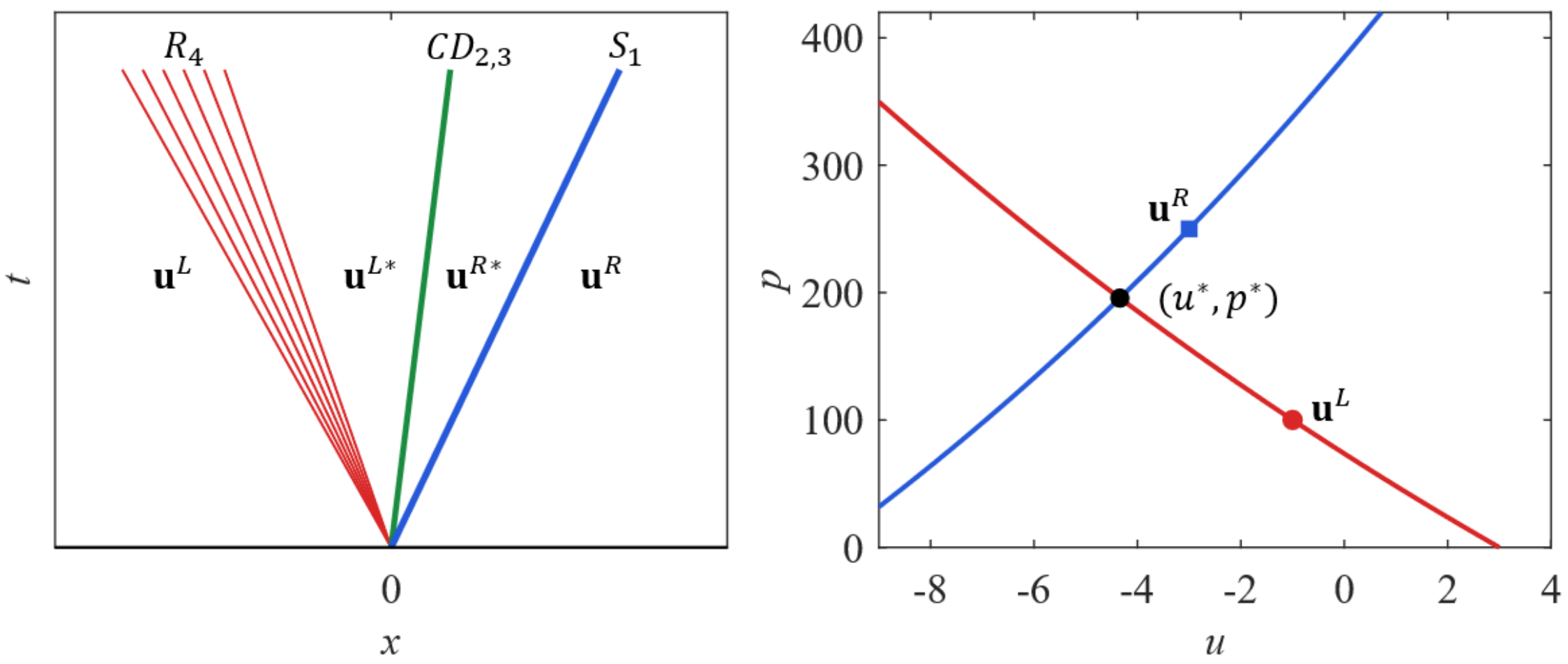

**Figure 2.** Left: Wave configuration of the Riemann problem, $GN_4 \circ CD_{2,3} \circ GN_1$, shown for a 4-rarefaction and a 1-shock. Right: Wave curves in the $(u, p)$ plane for test SR in Table 6 (a 4-shock and a 1-rarefaction); their intersection defines the intermediate state $(u^*, p^*)$ given by Eq. (46).

## 3.2. Exact Riemann solver of the hyperbolic subsystem

Eq. (12) can be semi-discretized as follows:

$$\frac{\partial \mathbf{u}}{\partial t} = -\frac{\mathbf{F}_{i+1/2} - \mathbf{F}_{i-1/2}}{\Delta x_i}, \tag{42}$$

where $\Delta x_i = x_{i+1/2} - x_{i-1/2}$ represents the local cell-size, and $\mathbf{F}_{i\pm 1/2}$ denote the numerical fluxes evaluated at the right and left interfaces of cell $i$, respectively. Following the Godunov flux formulation, the exact numerical flux at the interface can be computed directly from the intermediate state obtained from the solution of the Riemann problem as follows:

$$\mathbf{F}_{i+1/2} = \begin{cases} \mathbf{f}(\mathbf{u}^{L*}) & \text{if } u^* = u^{L*} = u^{R*} \geq 0, \\ \mathbf{f}(\mathbf{u}^{R*}) & \text{if } u^* = u^{L*} = u^{R*} \leq 0. \end{cases} \tag{43}$$

Since the merged contact discontinuity $CD_{2,3}$ merely connects $\mathbf{u}^{L*}$ and $\mathbf{u}^{R*}$, the intermediate state relevant to the Godunov flux depends solely on the interaction between the $GN_1$ and $GN_4$.

By algebraically combining Eqs. (36) and (37), the intermediate velocity can be expressed explicitly as a function of the intermediate pressure. For the 1-wave,

$$u^* = gn_1(\mathbf{u}^R, p^*) = \begin{cases} u^R + \alpha^R \left( \sqrt{\dfrac{p^* + \rho_o c_o^2}{p^R + \rho_o c_o^2}} - \sqrt{\dfrac{p^R + \rho_o c_o^2}{p^* + \rho_o c_o^2}} \right) & \text{for } p^* > p^R, \\ u^R + \alpha^R \log \left( \dfrac{p^* + \rho_o c_o^2}{p^R + \rho_o c_o^2} \right) & \text{for } p^* \leq p^R, \end{cases}, \tag{44}$$

and for the 4-wave,

$$u^* = gn_4(\mathbf{u}^L, p^*) = \begin{cases} u^L - \alpha^L \left( \sqrt{\dfrac{p^* + \rho_o c_o^2}{p^L + \rho_o c_o^2}} - \sqrt{\dfrac{p^L + \rho_o c_o^2}{p^* + \rho_o c_o^2}} \right) & \text{for } p^* > p^L, \\ u^L - \alpha^L \log \left( \dfrac{p^* + \rho_o c_o^2}{p^L + \rho_o c_o^2} \right) & \text{for } p^* \leq p^L, \end{cases} \tag{45}$$

The intermediate state relevant to the Godunov flux is then obtained by solving the nonlinear equation, i.e., by locating the intersection of the two wave curves shown in Fig. 2(b):

$$gn_1(\mathbf{u}^R, p^*) - gn_4(\mathbf{u}^L, p^*) = 0. \tag{46}$$

In practice, we first solve Eq. (46) to obtain the intermediate pressure $p^*$. Once $p^*$ is determined, the intermediate velocity $u^*$ is evaluated by substituting $p^*$ into either Eq. (44) or Eq. (45). Using the definitions of $\alpha$, the corresponding intermediate densities $\rho^{L*}$ and $\rho^{R*}$ can then be computed. This yields the left and right intermediate states, $\mathbf{u}^{L*}$ and $\mathbf{u}^{R*}$. As the shock and rarefaction waves do not modify the passive variable $\theta$, one has $\theta^{L*} = \theta^L$ and $\theta^{R*} = \theta^R$. Finally, based on the sign of the intermediate velocity $u^*$, the Godunov flux is evaluated using either $\mathbf{u}^{L*}$ (if $u^* > 0$) or $\mathbf{u}^{R*}$ (if $u^* < 0$).

*Remark*. As discussed in [17], the steady solution from the entropically damped artificial compressibility method retains an $O(\mathrm{Ma}^2)$ discrepancy from the incompressible-limit solution. This is because of the pressure-advection term in the EDAC equation (8). To achieve full convergence to the steady solution of incompressible Navier–Stokes equations, one may switch back to the original artificial-compressibility formulation once the pressure unsteadiness becomes sufficiently small (see [17]). The intermediate states of the Riemann problem for variable-density incompressible flows, based on the original artificial-compressibility method, was proposed by Bassi et al. [20] and is given as follows:

$$
\begin{cases}
u^* = u^{L*} = u^{R*} = \dfrac{p^R - p^L + \rho^R u^R \lambda_4^{AC}(\mathbf{u}^R) - \rho^L u^L \lambda_1^{AC}(\mathbf{u}^L)}{\rho^R \lambda_4^{AC}(\mathbf{u}^R) - \rho^L \lambda_1^{AC}(\mathbf{u}^L)}, \\
p^* = p^R + \rho^R \lambda_4^{AC}(\mathbf{u}^R)(u^R - u^*), \\
\rho^{L*} = \dfrac{\rho^L \lambda_1^{AC}(\mathbf{u}^L)}{u^* - \lambda_4^{AC}(\mathbf{u}^L)} \text{ and } \rho^{R*} = \dfrac{\rho^R \lambda_4^{AC}(\mathbf{u}^R)}{u^* - \lambda_1^{AC}(\mathbf{u}^R)}, \\
\theta^{L*} = \theta^L \text{ and } \theta^{R*} = \theta^R,
\end{cases}
\tag{47}
$$

where $\lambda_1^{AC}(\mathbf{u}) = 0.5(u + \sqrt{u^2 + 4c^2\rho_o/\rho})$ and $\lambda_4^{AC}(\mathbf{u}) = 0.5(u - \sqrt{u^2 + 4c^2\rho_o/\rho})$. Furthermore, it is worth noting that the intermediate states of EDAC converge toward one another as $c_o$ increases. This is because the difference between EDAC and AC originates from the pressure–advection term, which is smaller than the velocity–divergence term by a factor of $O(\mathrm{Ma}^2)$. For the commonly adopted value $\mathrm{Ma} = 0.1$, the pressure-advection term contributes only about 1% of the magnitude of the velocity–divergence term. Therefore, when Eq. (47) is used as the initial guess for Eq.(46), the number of iterations can be significantly reduced. In our example, the iteration converged empirically to a tolerance of $10^{-13}$ within three steps.

## 3.3. A high-order finite-difference framework

The present section considers the $x$-split form of the EDAC-based density-variable incompressible Navier–Stokes equations given by Eq. (12) with

$$
\mathbf{u} = \begin{pmatrix} p \\ \rho \\ \rho u \\ \rho\theta \end{pmatrix}, \mathbf{f} = \begin{pmatrix} pu + \rho_o c_o^2 u \\ \rho u \\ \rho uu + p \\ \rho\theta u \end{pmatrix}, \mathbf{s} = \begin{pmatrix} \nu_p \dfrac{\partial^2 p}{\partial x^2} \\ 0 \\ \mu \dfrac{\partial^2 u}{\partial x^2} \\ \mu \dfrac{\partial^2 \theta}{\partial x^2} \end{pmatrix}.
\tag{48}
$$

The finite difference equation to discretize such a problem can be written as:

$$\mathbf{u}_i^{n+1} = \mathbf{u}_i^n - \Delta t \mathcal{L}(\mathbf{u}_i^n), \tag{49}$$

where $\Delta t$ represents the time-step size, and $\mathcal{L}$ represents the spatial operator, given by

$$\mathcal{L}(\mathbf{u}_i^n) = \frac{1}{\Delta x_i} \left[ \hat{\mathbf{F}}(\mathbf{u}_{i+1/2}^L, \mathbf{u}_{i+1/2}^R) - \hat{\mathbf{F}}(\mathbf{u}_{i-1/2}^L, \mathbf{u}_{i-1/2}^R) \right] - \mathbf{S}(\mathbf{u}_i^n), \tag{50}$$

where $\mathbf{u}_{i+1/2}^L$ and $\mathbf{u}_{i+1/2}^R$ represent the left- and right-side states at the cell interface reconstructed from $\mathbf{u}_i^n$, $\hat{\mathbf{F}}$ represents the numerical flux (e.g., Lax-Friedrichs flux, HLLC flux, Godunov flux), and $\mathbf{S}$ represents the operator for source approximation.

To achieve a high-order of accuracy, a high-order WENO interpolation [42] is used to compute $\mathbf{u}_{i+1/2}^L$ and $\mathbf{u}_{i+1/2}^R$. Subsequently, the “alternative WENO” (A-WENO) method [43,44] is employed to compute the corresponding high-order numerical fluxes. For the source terms, the centered WENO (C-WENO) scheme in [45] is employed to approximate the second derivative. In Eq. (49), the explicit Euler scheme is used for time marching. This study extends it to higher-order temporal accuracy by employing a third-order Runge–Kutta scheme as [46]:

$$\begin{cases} \mathbf{u}^{(1)} = \mathbf{u}^n - \Delta t \mathcal{L}(\mathbf{u}^n), \\ \mathbf{u}^{(2)} = \dfrac{3}{4}\mathbf{u}^n + \dfrac{1}{4}\left[\mathbf{u}^{(1)} - \Delta t \mathcal{L}\left(\mathbf{u}^{(1)}\right)\right], \\ \mathbf{u}^{n+1} = \dfrac{1}{3}\mathbf{u}^n + \dfrac{2}{3}\left[\mathbf{u}^{(2)} - \Delta t \mathcal{L}\left(\mathbf{u}^{(2)}\right)\right]. \end{cases} \tag{51}$$

Recall that, in the eigenvalue formulation, the density appears in the denominator of the square-root term. Therefore, the density must remain strictly positive; otherwise, the argument of the square root may become negative, yielding complex-valued eigenvalues and causing the time integration to diverge. To enforce the positive-density condition $\rho > 0$ and enhance numerical stability, the positivity-preserving limiter (e.g., [47,48]) can be implemented. The present study implements the flux limiter proposed by Hu et al. [48] for positive density. On the other hand, the pressure does not need to remain positive, since $p$ in Eq. (48) represents the fluctuating component introduced by the pseudo-compressibility approach [17,38].

Two implementation details are important for achieving the expected accuracy. First, in smooth regions, $\mathbf{u}_{i+1/2}^{L}$ and $\mathbf{u}_{i+1/2}^{R}$ are $r$-th-order approximations to the same point value and therefore differ by $O(\Delta x^r)$. Solving the Riemann problem between these nearly identical states is unnecessary and, as shown in Sect. 4.1, slightly degrades the measured accuracy: the symmetric mean $\frac{1}{2}\left(\mathbf{u}_{i+1/2}^{L} + \mathbf{u}_{i+1/2}^{R}\right)$ cancels the leading odd-order dissipative error and gains one order of accuracy. The exact solver is therefore invoked only where $\sum_{m} \left|\mathbf{u}_{i+1/2,m}^{R} - \mathbf{u}_{i+1/2,m}^{L}\right| > \varepsilon_J$ , where $\varepsilon_J$ is a tolerance whose value is stated with each computation, and the arithmetic mean is used elsewhere. The resulting scheme combines an exact Godunov flux near discontinuities with a central flux in smooth regions. Second, for a $(2k-1)$-th-order A-WENO scheme, the correction at each interface requires $2k-1$ neighboring point-value fluxes, each evaluated from an $r$-point interpolation stencil. In the present study, to avoid the additional cost of evaluating cell-centered fluxes, the correction is constructed directly from the already computed interface fluxes following [44]. The resulting halo width is therefore $(r-1)/2+k$ nodes, giving five nodes for the fifth-order scheme ($k=3, r=5$) used here; a formulation based on differences of cell-centered fluxes would not require the same halo width. An insufficient halo contaminates the outermost interior nodes through the boundary treatment and introduces an error floor that persists under mesh refinement, even for periodic problems.

The numerical algorithm is summarized in Table 1, in which we consider two type schemes for the numerical flux step: (i) an exact Riemann solver based on the Godunov flux constructed in Sect. 3.2 and (ii) approximate Riemann solvers based on the Lax-Friedrichs and HLLC fluxes (See the *remark* and Table 2).

*Remark*. (Numerical flux) The Lax-Friedrichs (LF) scheme is given by

$$\hat{\mathbf{F}}^{\mathrm{LF}}(\mathbf{u}_{i+1/2}^{L}, \mathbf{u}_{i+1/2}^{R}) = \frac{1}{2}\left[\mathbf{f}(\mathbf{u}_{i+1/2}^{R}) + \mathbf{f}(\mathbf{u}_{i+1/2}^{L}) - \hat{\alpha}(\mathbf{u}_{i+1/2}^{R} - \mathbf{u}_{i+1/2}^{L})\right], \tag{52}$$

with $\hat{\alpha} = \max\limits_{\mathbf{u}}|\mathbf{f}'(\mathbf{u})|$ denotes an upper bound on the characteristic speed. When $\hat{\alpha}$ represents a single global bound, i.e., $\hat{\alpha} = \max\limits_{\mathbf{u}\in\Omega}|\mathbf{f}'(\mathbf{u})|$ with $\Omega$ denoting the entire computational domain, the scheme becomes the global LF (GLF) flux. When $\hat{\alpha}$ is evaluated locally at each interface, i.e., $\hat{\alpha} = \max\limits_{\mathbf{u}\in\{\mathbf{u}^{L},\mathbf{u}^{R}\}}|\mathbf{f}'(\mathbf{u})|$, the scheme corresponds to the local LF (LLF) scheme. In the HLLC (Harten Lax van-Leer with contact) scheme

$$\hat{\mathbf{F}}^{\mathrm{HLLC}}(\mathbf{u}_{i+1/2}^{L}, \mathbf{u}_{i+1/2}^{R}) = \begin{cases} \mathbf{f}(\mathbf{u}_{i+1/2}^{L}) + \lambda_4(\mathbf{u}_{i+1/2}^{L})(\mathbf{u}_{i+1/2}^{L*} - \mathbf{u}_{i+1/2}^{L}) & u^* > 0, \\ \mathbf{f}(\mathbf{u}_{i+1/2}^{R}) + \lambda_1(\mathbf{u}_{i+1/2}^{R})(\mathbf{u}_{i+1/2}^{R*} - \mathbf{u}_{i+1/2}^{R}) & u^* \leq 0, \end{cases} \tag{53}$$

where the intermediate states $\mathbf{u}_{i+1/2}^{L*}$ and $\mathbf{u}_{i+1/2}^{R*}$ are approximated using Eq. (47), taking into account that the difference between AC and EDAC diminishes as the Mach number decreases. Similarly, the approximate Godunov scheme—i.e., Eq. (43) with the intermediate states of Eq. (47)—is also considered. Table 2 summarizes the numerical fluxes examined in this study.

Table 1. Numerical algorithm for one Runge–Kutta stage

| Step | Procedure |
| --- | --- |
| 1: | Obtain $\mathbf{u}_{i+1/2}^{L}$ and $\mathbf{u}_{i+1/2}^{R}$ using the WENO interpolation |
| 2: | Compute the numerical flux |
| 3: | Compute the high-order numerical flux using the A-WENO method |
| 4: | Modify the density flux using the positivity-preserving limiter |
| 5: | Compute the source term using the C-WENO method |
| 6: | Conduct the time-marching |
| 7: | Impose the boundary condition |

Table 2. Numerical fluxes examined in this work.

| No. | Flux | Description |
| --- | --- | --- |
| 1 | EG | Exact Godunov flux, from the Newton solution of Eq. (46) |
| 2 | GLF | Global Lax–Friedrichs flux, Eq. (52) with a single bound |
| 3 | LLF | The local Lax–Friedrichs flux, Eq. (52) with an interface-wise bound |
| 4 | HLLC | HLLC flux, Eq. (53), with the intermediate state of Eq. (47) |
| 5 | AG | Godunov flux, Eq. (43), with the intermediate state of Eq. (47) |

where the abbreviations are used throughout Sect. 4.

## 3.4. Extension to multi-dimensional problem

In two dimensions, the system is written in conservative form

$$\frac{\partial \mathbf{u}}{\partial t} + \frac{\partial \mathbf{f}}{\partial x} + \frac{\partial \mathbf{g}}{\partial y} = \mathbf{s}, \tag{54}$$

with

$$\mathbf{u} = \begin{pmatrix} p \\ \rho \\ \rho u \\ \rho v \end{pmatrix}, \mathbf{f} = \begin{pmatrix} (p + \rho_o c_o^2)u \\ \rho u \\ \rho u^2 + p \\ \rho uv \end{pmatrix}, \mathbf{g} = \begin{pmatrix} (p + \rho_o c_o^2)v \\ \rho v \\ \rho uv \\ \rho v^2 + p \end{pmatrix}, \tag{55}$$

where $\mathbf{s}$ contains the pressure diffusion terms $\nu_p \nabla^2 p$, the viscous term $\mu \nabla^2 u_j$, and the body force. The two flux vectors have identical structure under exchange of the coordinate directions, and the three-dimensional case follows by adding the corresponding $z$-flux. The one-dimensional procedure of Sect. 3.3—WENO interpolation, Riemann solution, A-WENO correction, and positivity limiting—is therefore applied dimension by dimension along each coordinate line. At each face, the corresponding normal velocity enters the Riemann problem, while the tangential velocity remains constant across the acoustic waves and is advected across the contact in the same manner as the passive scalar $\theta$. The exact Riemann solver of Sect. 3.2 thus applies without modification to each coordinate direction. The parabolic terms are likewise evaluated dimension by dimension, using central WENO reconstruction of the first derivatives at the interfaces followed by differencing. All directional fluxes and source terms are combined within each Runge–Kutta stage, without temporal operator splitting. This extension is particularly simple for the present finite-difference formulation because the unknowns are point values. Unlike a high-order finite-volume formulation, no multidimensional face quadrature [49] or cell-average-to-point-value transformation [50] is required; the one-dimensional operator is simply applied along each coordinate direction, and the resulting contributions are summed [43,44]. The positivity-preserving limiter is applied simultaneously in all coordinate directions, with the admissible density margin distributed equally among the cell faces to enable independent face-wise limiting while preserving conservation.

# 4. Numerical examples

Unless stated otherwise, all computations use fifth-order A-WENO interpolation, the third-order TVD Runge–Kutta scheme of Eq. (51), $\rho_o = 1$, and $p_o = 0$. The artificial sound speed is defined by $c_o = 1/\mathrm{Ma}$, with the value of $\mathrm{Ma}$ specified for each test, and the interface switch of Sect. 3.3 uses $\varepsilon_J = 10^{-2}$. Errors are measured in the discrete $L_1$-norm over the interior nodes. Velocities are scaled by a unit reference speed $U$, so that, for $p = O(\rho U^2)$, the ratio of the pressure-advection term to the velocity–divergence term scales as $p/\rho_o c_o^2 = O(\mathrm{Ma}^2)$.

## 4.1. Convergence test

Two smooth periodic problems on $x \in [0, 1]$ are used to verify the design order of the scheme. The first considers the advection of density and a passive scalar. Setting $p \equiv 0$ and $u \equiv u_c$ satisfies the pressure and momentum equations of Eq. (11) identically and reduces the remaining equations to pure advection, yielding the exact solution

$$\rho(x, t) = 1 + \frac{1}{2}\sin[2\pi(x - u_c t)], \qquad \theta(x, t) = 1 + \frac{1}{2}\cos[2\pi(x - u_c t)]. \tag{56}$$

This problem isolates the linearly degenerate fields that distinguish the fluxes in Table 2. We take $u_c = 1$, $t = 0.1$, and $c_o = 25$, corresponding to $\mathrm{Ma} = 0.04$, with $\Delta t \propto \Delta x^{5/3}$ so that the third-order temporal error remains below the spatial error. All fluxes attain at least their design order, with the error decreasing to $1.4 \times 10^{-12}$ at $n_x = 320$ (Table 3). The Lax–Friedrichs fluxes are one to three orders of magnitude less accurate than the contact-resolving ones on the same mesh, consistent with Sect. 4.2.

In this advection test, the hybrid EG scheme exhibits approximately sixth-order convergence because of the hybrid treatment described in Sect. 3.3. For smooth solutions, the interpolated interface states differ by $O(\Delta x^5)$ and remain below the threshold $\varepsilon_J$, so that the symmetric mean used in place of the Godunov state cancels the leading odd-order truncation term. Setting $\varepsilon_J = 0$ and solving the Riemann problem at every interface restores fifth-order convergence and increases the error by a factor of 38 at $n_x = 320$, yielding the same values as AG and HLLC. Thus, the hybrid treatment improves both efficiency and accuracy for smooth solutions. For the discontinuous problems of Sect. 4.2, it changes the $L_1$-errors by at most $0.5\%$, while reducing the number of Riemann solves per time step by a factor of six and the runtime by a factor of 3.0.

To verify convergence with all characteristic fields active, we next consider the smooth initial condition:

$$p = 10\sin(2\pi x), \rho = 1 + \frac{1}{10}\sin(2\pi x + \pi/3), u = 1 + \frac{1}{10}\sin(2\pi x), \theta = 1 + \frac{1}{10}\cos(2\pi x). \tag{57}$$

The amplitudes are chosen so that no shock forms before $t = 0.01$. Since no closed-form solution is available, errors are measured against a reference solution computed with $n_x = 2560$ using the same time step. All five fluxes recover fifth-order convergence (Table 4).

Table 3. $L_1(\rho)$ errors and observed orders for the advection test using the five fluxes of Table 2.

| N | EG | | GLF | | LLF | | HLLC | | AG | |
|---|---|---|---|---|---|---|---|---|---|---|
| | $L_1$ error | order | $L_1$ error | order | $L_1$ error | order | $L_1$ error | order | $L_1$ error | order |
| 20 | 3.28E-05 | – | 1.95E-03 | – | 1.42E-03 | – | 6.68E-05 | – | 6.68E-05 | – |
| 40 | 5.03E-07 | 6.03 | 6.25E-05 | 4.96 | 4.60E-05 | 4.95 | 1.87E-06 | 5.16 | 1.87E-06 | 5.16 |
| 80 | 7.22E-09 | 6.12 | 1.95E-06 | 5.00 | 1.44E-06 | 5.00 | 5.53E-08 | 5.08 | 5.53E-08 | 5.08 |
| 160 | 9.24E-11 | 6.29 | 6.09E-08 | 5.00 | 4.49E-08 | 5.00 | 1.68E-09 | 5.04 | 1.68E-09 | 5.04 |
| 320 | 1.36E-12 | 6.08 | 1.89E-09 | 5.01 | 1.40E-09 | 5.01 | 5.22E-11 | 5.01 | 5.22E-11 | 5.01 |

where HLLC and AG agree to all digits shown because both evaluate the flux using the intermediate state of Eq. (47), which is identical for the two solvers in this test, where $p$ and $u$ are constant.

Table 4. $L_1(p)$ errors and observed orders for the fully excited smooth problem.

| N | EG | | GLF | | LLF | | HLLC | | AG | |
|---|---|---|---|---|---|---|---|---|---|---|
| | $L_1$ error | order | $L_1$ error | order | $L_1$ error | order | $L_1$ error | order | $L_1$ error | order |
| 20 | 9.47E-04 | – | 1.43E-03 | – | 1.36E-03 | – | 1.38E-03 | – | 1.41E-03 | – |
| 40 | 2.07E-05 | 5.52 | 4.58E-05 | 4.97 | 4.28E-05 | 4.99 | 4.37E-05 | 4.98 | 4.39E-05 | 5.00 |
| 80 | 5.05E-07 | 5.35 | 1.60E-06 | 4.84 | 1.49E-06 | 4.84 | 1.51E-06 | 4.86 | 1.50E-06 | 4.87 |
| 160 | 1.76E-08 | 4.84 | 5.27E-08 | 4.92 | 4.95E-08 | 4.91 | 5.00E-08 | 4.91 | 4.96E-08 | 4.92 |
| 320 | 7.18E-10 | 4.62 | 1.66E-09 | 4.99 | 1.56E-09 | 4.98 | 1.59E-09 | 4.98 | 1.57E-09 | 4.98 |

where the errors are measured against the $n_x = 2560$ reference solution.

## 4.2. Riemann problems

The Riemann problems are used to verify both the exact solver of Sect. 3.2 and the shock-capturing capability of the resulting numerical scheme. Four initial states are considered, chosen to realize all admissible combinations of elementary waves in the two genuinely nonlinear fields. A fifth test, HD (high density ratio), repeats the SS problem with the density ratio increased from 2 to 800 while keeping the pressures and velocities unchanged. The initial states and the corresponding intermediate states are listed in Table 6. The test labels indicate the wave configuration; for example, RS denotes a 4-rarefaction followed by a 1-shock. The exact reference solution is obtained by solving Eq. (46) for the intermediate pressure and substituting the result into the elementary-wave relations of Sect. 3.1 to construct the complete self-similar solution. The computational domain is $x \in [-0.5, 0.5]$, with the initial discontinuity at $x_o = 0$, and the final time is $t = 0.01$. Unless otherwise stated, $\mathrm{CFL} = 0.1$ and $c_o = 25$, corresponding to $\mathrm{Ma} = 0.04$.

The exact solver is first verified by comparing three independent constructions of the solution: (i) the Newton solution of Eq. (46), (ii) the intersection of the numerically sampled $GN_4$ and $GN_1$ wave curves in the $(u, p)$ plane, and (iii) direct self-similar evaluation of Eqs. (36), (37), and (40) along $x/t$. The three solutions agree to within $2 \times 10^{-8}$ in $p^*$ and $6 \times 10^{-11}$ in $\rho^*$ for all four tests, with the discrepancy determined by the sampling resolution of the second construction. The Newton residual reaches round-off, $| g_{n1} - g_{n4} | \leq 6 \times 10^{-15}$, and the invariance of $\alpha$ across the two genuinely nonlinear waves, Eq. (25), is recovered to machine precision. Using the artificial-compressibility state of Eq. (47) as the initial guess, the Newton iteration reaches a tolerance of $10^{-13}$ within three iterations for all tests.

Figure 3 compares the numerical solutions obtained with the five fluxes of Table 2 against the exact solution on $n_x = 200$ nodes. All four wave configurations are captured without spurious oscillations, and the passive scalar remains monotone. At the merged contact discontinuity $CD_{2,3}$, EG, AG, and HLLC resolve the contact within two to three nodes, whereas GLF and LLF smear it over five to six nodes (Fig. 4). This difference is confined to the linearly degenerate fields, since $p$ and $u$ remain continuous across the contact. Accordingly, EG, AG, and HLLC yield smaller errors in $\rho$ and $\theta$ (Table 7). The genuinely nonlinear fields are captured equally well by all five fluxes: at $n_x = 800$, the two acoustic shocks of test SS span five to seven cells and lie within one cell of their exact positions for every flux. The spread in $L_1(p)$ and $L_1(u)$ therefore reflects sub-cell differences in shock position rather than a systematic ordering among the fluxes. As expected for discontinuous solutions, all five fluxes exhibit first-order $L_1$ convergence (Fig. 5).

At $\mathrm{Ma} = 0.04$, AG closely reproduces EG without requiring the nonlinear iteration of the exact solver. Across the four Riemann problems, the two agree to within $3\%$ in all reported fields. At $n_x = 800$, evaluation of the AG flux requires 19% of the cost of EG, while the complete computation requires approximately 60% of the wall time. The smaller reduction in total cost reflects the common cost of WENO reconstruction, Runge–Kutta integration, and boundary treatment. These results are summarized in Table 8. The dependence of the approximation on $\mathrm{Ma}$ is examined in Sect. 4.3.

The HD test examines whether this agreement persists at large density ratio. Without the positivity-preserving limiter, both EG and AG fail: the interpolated interface density becomes nonphysical, leading to complex wave speeds, although the nodal density remains positive. The failure therefore originates from the WENO undershoot at the interface rather than from the choice of numerical flux. At a density ratio of 800, even an undershoot corresponding to a small fraction of the heavy-phase density becomes comparable to the light-phase density. With the positivity-preserving limiter of Sect. 3.3 applied, both calculations remain positive and complete successfully, with EG and AG agreeing to within $10\%$ in all reported norms (Table 5). The agreement between AG and EG therefore persists at large density ratio, whereas numerical robustness requires a bound-preserving limiter and is largely independent of the choice between the two fluxes.

Finally, we examined two choices of wave speeds for the HLLC flux of Eq. (53): the artificial-compressibility speeds $\lambda_4^{AC}(\mathbf{u}^L)$ and $\lambda_1^{AC}(\mathbf{u}^R)$, which are consistent with the intermediate states of Eq. (47), and the EDAC speeds $u \mp \alpha$ used in Eq. (53). The EDAC speeds yielded smaller errors in three of the four tests; for example, for the RS test at $n_x = 400$, $L_1(p) = 6.89 \times 10^{-1}$, compared with $8.14 \times 10^{-1}$ using the AC speeds. Eq. (53) is therefore retained in its present form.

Table 5. Effect of the positivity-preserving limiter on test HD.

| | flux | $L_1(p)$ | $L_1(\rho)$ | $L_1(u)$ | $L_1(\theta)$ |
|---|---|---|---|---|---|
| $\mathrm{Ma} = 0.01$ | | | | | |
| no limiter | EG | diverges | | | |
| | AG | diverges | | | |
| limiter on | EG | 1.435E-01 | 1.545E-04 | 2.971E-02 | 6.149E-04 |
| | AG | 1.382E-01 | 1.546E-04 | 2.823E-02 | 6.150E-04 |
| $\mathrm{Ma} = 0.04$ | | | | | |
| no limiter | EG | diverges | | | |
| | AG | diverges | | | |
| limiter on | EG | 4.490E-02 | 4.252E-04 | 3.334E-02 | 8.180E-04 |
| | AG | 4.170E-02 | 4.260E-04 | 3.000E-02 | 8.187E-04 |

where $\rho^R/\rho^L = 800$ and $n_x = 400$, and the $L_1$ errors are measured against the exact solution. Without the limiter, the interpolated interface density becomes negative, rendering the wave speeds complex and causing both fluxes to fail. With the limiter, both computations complete successfully, and their errors differ by at most 10%.

Table 6. Left, right, and intermediate states for the Riemann problems.

| Test | $\mathbf{u}^L$ | | | | $\mathbf{u}^R$ | | | | $\mathbf{u}^*$ | |
|---|---|---|---|---|---|---|---|---|---|---|
| | $p^L$ | $\rho^L$ | $u^L$ | $\theta^L$ | $p^R$ | $\rho^R$ | $u^R$ | $\theta^R$ | $p^*$ | $u^*$ |
| SS | 20 | 1.00 | 3 | 1.20 | 10 | 2.00 | −3 | 1.00 | 111.2243 | −0.3621 |
| RR | 20 | 1.00 | −3 | 1.20 | 30 | 2.00 | 3 | 1.00 | −59.5052 | 0.3409 |
| SR | 100 | 1.00 | −1 | 1.20 | 250 | 2.00 | −3 | 1.00 | 195.6911 | −4.3403 |
| RS | 200 | 1.00 | −3 | 1.20 | 10 | 2.00 | −3 | 1.00 | 121.2801 | −0.1196 |
| HD | 20 | 0.00125 | 3 | 1.20 | 10 | 1.00 | −3 | 1.00 | 24.8817 | −2.4162 |

where the intermediate state is obtained from Eq. (46) for $\mathrm{Ma} = 0.04$.

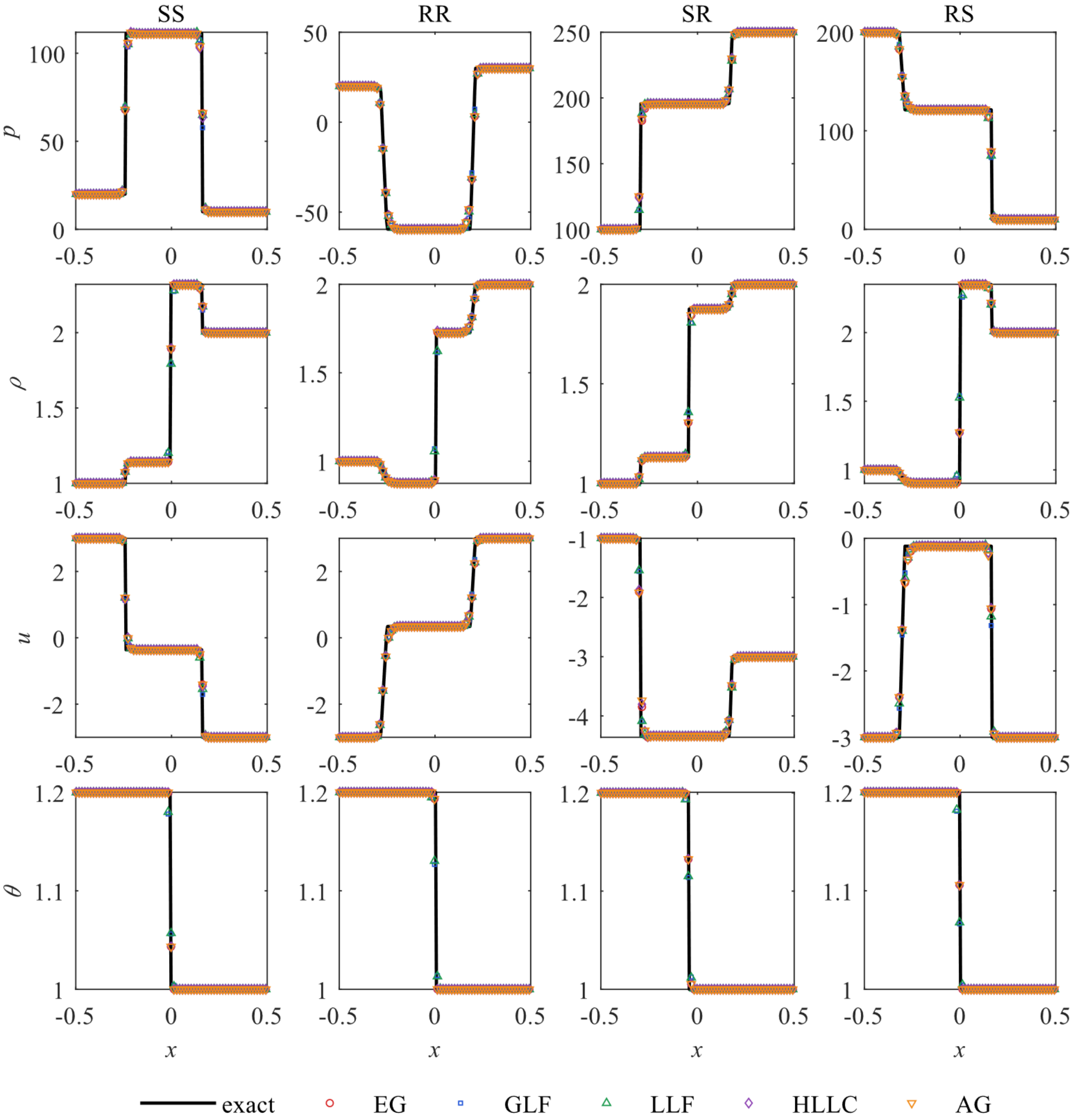

**Figure 3.** Riemann problems at $n_x = 200$, $\mathrm{Ma} = 0.04$, and $t = 0.01$. Solid lines denote the exact solutions, and symbols denote the five numerical fluxes of Table 2, plotted at every third node for visual separation. Rows from top to bottom show $p$, $\rho$, $u$, and $\theta$, respectively. At this scale, the numerical solutions are indistinguishable away from the discontinuities; Fig. 4 provides an enlarged view of the contact region.

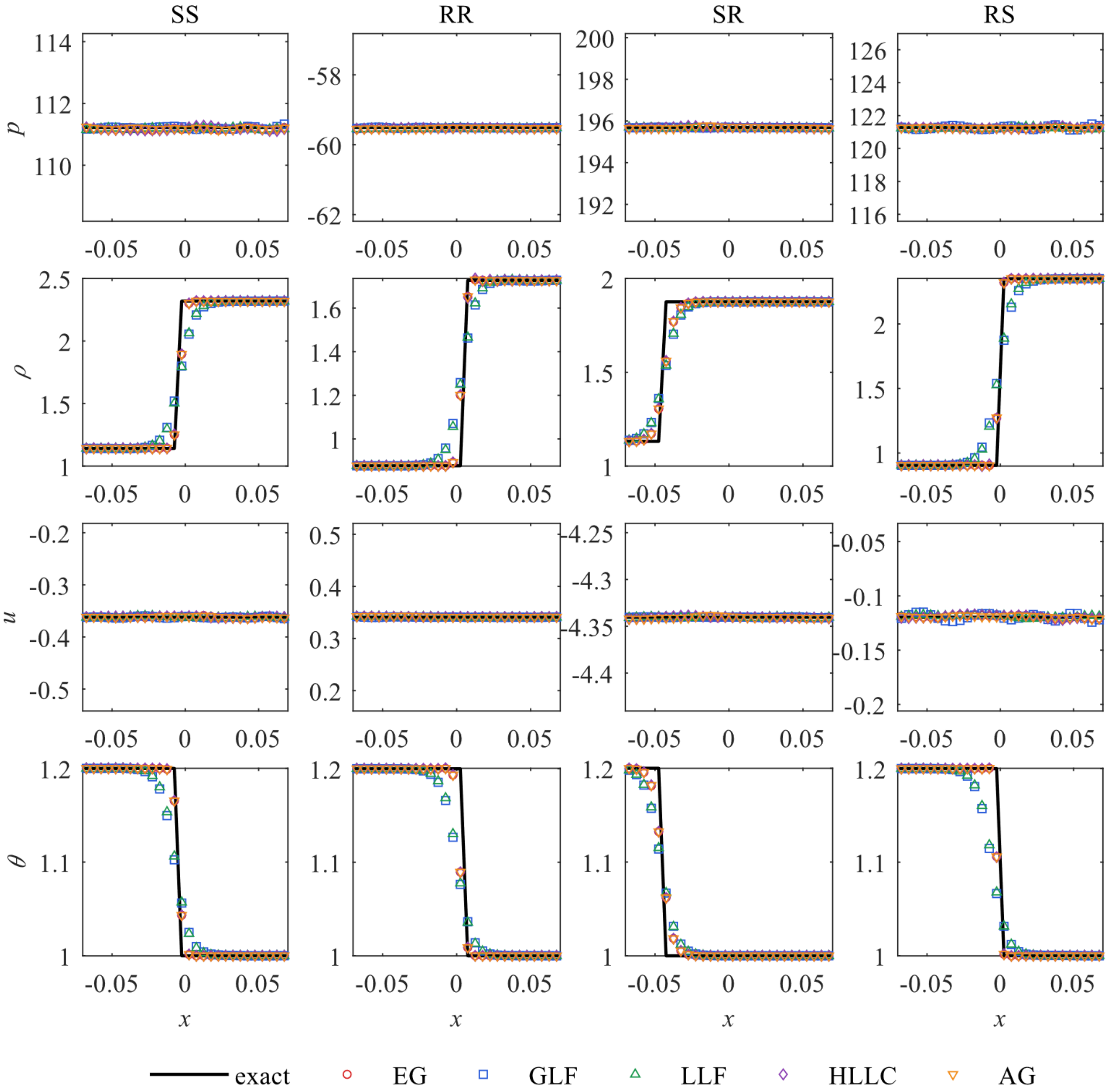

**Figure 4.** Detail of the merged contact discontinuity $CD_{2,3}$ for the five numerical fluxes of Table 2 at $n_x = 200$. Rows from top to bottom show $p$, $\rho$, $u$, and $\theta$, respectively. The $p$ and $u$ axes span $\pm 3\%$ of the range of the corresponding variable across the test because both variables are constant across $CD_{2,3}$; autoscaling would otherwise magnify round-off errors into apparent oscillations. The EG, AG, and HLLC symbols overlap almost everywhere.

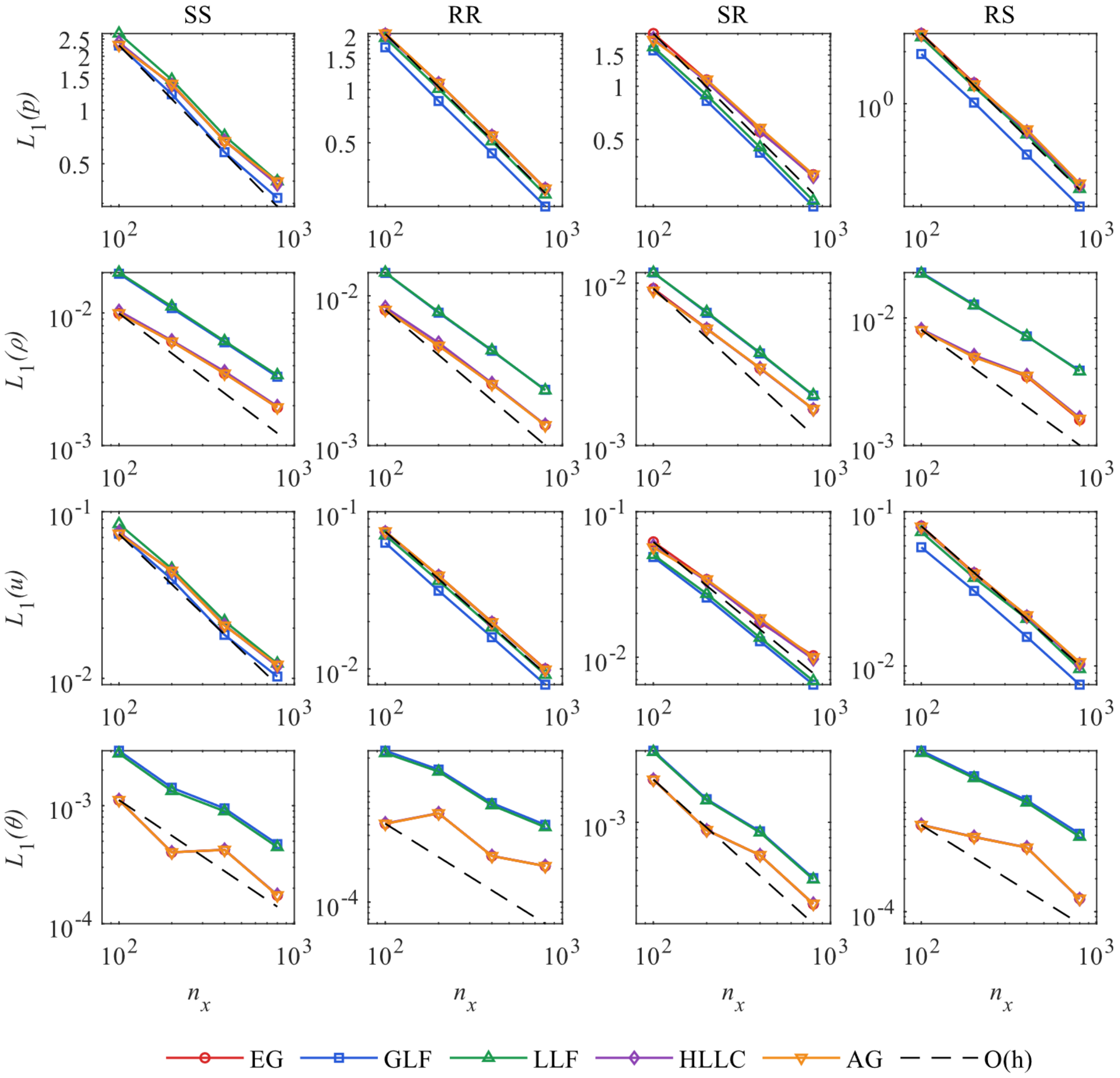

**Figure 5.** $L_1$ errors versus the number of nodes for the five numerical fluxes, shown for each of the four state components. The dashed line indicates first-order convergence and is anchored at the coarsest EG point in each panel. The two groups identified in Table 7 are clearly distinguished: for $\rho$ and $\theta$, the contact-resolving fluxes (EG, AG, and HLLC) generally yield smaller errors than the Lax–Friedrichs fluxes, whereas the ordering of the $p$ and $u$ errors depends on the test and mesh resolution.

Table 7. $L_1$ errors for the Riemann problems at $n_x = 800$.

| Test | Flux | $L_1(p)$ | $L_1(\rho)$ | $L_1(u)$ | $L_1(\theta)$ |
| --- | --- | --- | --- | --- | --- |
| SS | EG | 3.99E-01 | 1.94E-03 | 1.21E-02 | 1.74E-04 |
| | GLF | 3.22E-01 | 3.31E-03 | 1.02E-02 | 4.72E-04 |
| | LLF | 3.99E-01 | 3.40E-03 | 1.23E-02 | 4.46E-04 |
| | HLLC | 3.83E-01 | 1.98E-03 | 1.18E-02 | 1.76E-04 |
| | AG | 3.98E-01 | 1.94E-03 | 1.21E-02 | 1.74E-04 |
| RR | EG | 2.76E-01 | 1.37E-03 | 9.98E-03 | 2.12E-04 |
| | GLF | 2.18E-01 | 2.36E-03 | 7.94E-03 | 4.99E-04 |
| | LLF | 2.55E-01 | 2.34E-03 | 9.18E-03 | 4.75E-04 |
| | HLLC | 2.73E-01 | 1.38E-03 | 9.83E-03 | 2.12E-04 |
| | AG | 2.75E-01 | 1.37E-03 | 9.89E-03 | 2.11E-04 |
| | EG | 3.17E-01 | 1.68E-03 | 1.02E-02 | 3.07E-04 |
| | GLF | 2.09E-01 | 2.03E-03 | 6.47E-03 | 4.47E-04 |
| SR | LLF | 2.26E-01 | 2.04E-03 | 6.86E-03 | 4.39E-04 |
| | HLLC | 3.08E-01 | 1.67E-03 | 9.68E-03 | 3.09E-04 |
| | AG | 3.17E-01 | 1.68E-03 | 9.98E-03 | 3.09E-04 |
| | EG | 3.38E-01 | 1.59E-03 | 1.03E-02 | 1.32E-04 |
| | GLF | 2.54E-01 | 3.86E-03 | 7.57E-03 | 5.16E-04 |
| RS | LLF | 3.21E-01 | 3.81E-03 | 9.56E-03 | 4.85E-04 |
| | HLLC | 3.37E-01 | 1.66E-03 | 1.03E-02 | 1.30E-04 |
| | AG | 3.45E-01 | 1.62E-03 | 1.06E-02 | 1.31E-04 |

Table 8. Performance comparison of the five numerical fluxes at $\mathrm{Ma} = 0.04$.

| Test | iterative | contact | cost | | error relative to EG | | | |
|---|---|---|---|---|---|---|---|---|
| | | | flux | run | $p$ | $\rho$ | $u$ | $\theta$ |
| EG | yes, 1.9 | 2–3 | 100% | 100% | 1.00 | 1.00 | 1.00 | 1.00 |
| AG | no | 2–3 | 19% | 60% | 1.00 | 1.00 | 1.00 | 1.00 |
| HLLC | no | 2–3 | 33% | 64% | 0.98 | 1.01 | 0.98 | 1.00 |
| LLF | no | 5–6 | 16% | 55% | 0.90 | 1.77 | 0.88 | 2.48 |
| GLF | no | 5–6 | 10% | 53% | 0.75 | 1.76 | 0.75 | 2.61 |

where AG is applied at every face as defined in Table 2. *Contact* denotes the number of nodes over which $CD_{2,3}$ is spread (Fig. 4). *Flux* denotes the computational cost of the numerical-flux evaluation alone, averaged over 200 evaluations using face states from a partially evolved solution, and *Runtime* denotes the wall-clock time of a complete computation. Both are measured at $n_x = 800$ and normalized by the corresponding EG value. The error columns report the $L_1$ errors from Table 7 relative to EG, averaged over the four tests; 1.00 therefore indicates the same average error as EG.

## 4.3 EDAC and AC intermediate states as the Mach number varies

The AG flux of Table 2 evaluates the EDAC flux using the intermediate state of the artificial-compressibility (AC) Riemann problem, Eq. (47), rather than the exact EDAC state. We therefore examine how the two intermediate states approach one another as $\mathrm{Ma} \to 0$ for each of the four admissible wave configurations. The states of Table 6 are not suitable for this purpose because their relatively large pressure jumps cause some wave configurations to change or lose admissibility as $\mathrm{Ma}$ is varied. Instead, Table 9 defines states on the incompressible scale, with unit characteristic velocity and pressure differences of $O(\rho U^2)$, for which all four configurations remain admissible over $0.01 \leq \mathrm{Ma} \leq 1$. The wave configuration was verified at each of 41 Mach numbers in this interval. The closed-form AC state of Eq. (47) also agrees with the independently constructed AC Riemann solution to within $1.4 \times 10^{-14}$.

Figure 6 compares the intermediate states of the EDAC and AC systems, $p^*$, $u^*$, $\rho_L^*$, and $\rho_R^*$, together with the two outer wave speeds. The differences are normalized by $\Pi = |p^R - p^L| + \bar{\rho} c_o |u^R - u^L|$ for pressure, $V = |u^R - u^L| + |p^R - p^L|/(\bar{\rho} c_o)$ for velocity, the corresponding initial density for each intermediate density, and $c_o$ for the outer wave speeds, where $\bar{\rho} = (\rho^L + \rho^R)/2$. All normalized differences vanish at integer orders as $\mathrm{Ma} \to 0$ (Table 10). For the velocity-driven configurations, the normalized differences in $p^*$ and $\rho^*$ scale as $O(\mathrm{Ma}^2)$, whereas those in $u^*$ and the outer wave speeds scale as $O(\mathrm{Ma})$. For the pressure-driven configurations, the normalized differences scale as $O(\mathrm{Ma}^4)$ for the intermediate pressure and densities and $O(\mathrm{Ma}^2)$ for the intermediate velocity and outer wave speeds. The nonmonotonic dips in two curves near $\mathrm{Ma} \simeq 0.3$ correspond to isolated crossings of individual state components, whose locations depend on the prescribed Riemann data. For $\mathrm{Ma} \lesssim 0.1$, all differences follow the asymptotic orders reported in Table 10.

For the velocity-driven configurations, the first-order normalized difference in the outer wave speeds follows directly from their characteristic structures. The EDAC speeds are $u \pm \alpha$, whereas the AC speeds are $\lambda_{1,4}^{AC} = \frac{1}{2}\left(u \pm \sqrt{u^2 + 4\rho_o c_o^2/\rho}\right)$, yielding an $O(u/c_o) = O(\mathrm{Ma})$ difference when normalized by $c_o$. Thus, although the pressure-advection term is $O(\mathrm{Ma}^2)$ relative to the velocity-divergence term, its inclusion changes the characteristic structure: the outer EDAC fields are genuinely nonlinear, whereas their AC counterparts are linearly degenerate, as established in Sect. 2.3. For the velocity-driven configurations, the normalized differences in intermediate pressure and density scale as $O(\mathrm{Ma}^2)$. In the pressure-driven configurations, the induced intermediate velocity scales as $u^* = O(\mathrm{Ma})$. The leading $O(\mathrm{Ma}^2)$ correction to the pressure-matching equation is proportional to the leading-order residual between the left and right intermediate velocities and therefore vanishes at the AC intermediate pressure, yielding an $O(\mathrm{Ma}^4)$ difference in the intermediate pressure. The intermediate-density differences likewise scale as $O(\mathrm{Ma}^4)$. The absolute difference in intermediate velocity is $O(\mathrm{Ma}^3)$, corresponding to a normalized difference of $O(\mathrm{Ma}^2)$ when scaled by the induced-velocity scale $O(\mathrm{Ma})$. Similarly, the outer-wave-speed differences, normalized by $c_o$, scale as $O(\mathrm{Ma}^2)$, consistent with Table 10.

At $\mathrm{Ma} = 0.1$, the intermediate quantities entering the AG flux, $p^*$, $u^*$, and $\rho^*$, differ from their exact EDAC counterparts by approximately $0.5\%$ or less in all four configurations, whereas the outer wave speeds differ by up to $5.4\%$. Table 11 assesses the corresponding effect on the complete numerical scheme by measuring the difference between EG and AG relative to the discretization error of EG. For a consistent comparison, the interface switch of Sect. 3.3 is applied to both fluxes; otherwise, the comparison also includes the difference between the central treatment used by EG in smooth regions and the Godunov treatment used by AG.

With the same switch applied to both fluxes, the EG–AG difference remains below $8\%$ of the discretization error for all four configurations up to $\mathrm{Ma} = 0.05$, and below $1\%$ for the velocity-driven cases. The difference becomes increasingly visible for $\mathrm{Ma} \geq 0.1$, reaching $11$–$35\%$ at $\mathrm{Ma} \geq 0.5$. These results support the use of the closed-form AG flux for $\mathrm{Ma} \lesssim 0.05$, while the exact solver becomes increasingly relevant as $\mathrm{Ma}$ increases beyond approximately $0.1$. The two-phase examples below therefore use $\mathrm{Ma} = 0.04$ or $0.1$, with the exact solver.

Table 9. Initial states for the Mach-number study.

| | $u^L$ | $u^R$ | $p^L$ | $p^R$ | driven by |
|---|---|---|---|---|---|
| SS | +1 | −1 | 1 | 1 | converging velocity |
| RR | −1 | +1 | 1 | 1 | diverging velocity |
| SR | 0 | 0 | 1 | 2 | pressure jump |
| RS | 0 | 0 | 2 | 1 | pressure jump |

where $\rho^L = 1$, $\rho^R = 2$, $\theta^L = 1$, and $\theta^R = 0$ in all four configurations. Each configuration is defined by the sign pattern of the initial data, which remains unchanged over the entire range of Mach numbers considered.

Table 10. Observed orders of the normalized differences between the EDAC and AC intermediate states and outer wave speeds, fitted over $0.01 \leq \mathrm{Ma} \leq 0.1$ using the normalization of Figure 6.

| | $p^*$ | $u^*$ | $\rho^{L*}$ | $\rho^{R*}$ | $S_L$ | $S_R$ |
|---|---|---|---|---|---|---|
| SS | 2.00 | 1.00 | 2.15 | 1.98 | 1.18 | 0.85 |
| RR | 1.99 | 1.00 | 1.82 | 2.00 | 1.03 | 1.01 |
| SR | 3.99 | 2.00 | 4.00 | 3.99 | 2.00 | 2.00 |
| RS | 3.99 | 2.00 | 3.99 | 4.00 | 2.00 | 2.00 |

Table 11. Differences between the EG and AG solutions for the states of Table 9.

| | | Ma | | | | | | |
|---|---|---|---|---|---|---|---|---|
| | | 0.01 | 0.02 | 0.05 | 0.1 | 0.2 | 0.5 | 1.0 |
| Same Switch | SS | 0.0006 | 0.0019 | 0.0098 | 0.034 | 0.045 | 0.32 | 0.29 |
| | RR | 0.0006 | 0.0013 | 0.0045 | 0.083 | 0.047 | 0.11 | 0.26 |
| | SR | 0.017 | 0.076 | 0.017 | 0.047 | 0.075 | 0.17 | 0.18 |
| | RS | 0.030 | 0.055 | 0.017 | 0.21 | 0.099 | 0.18 | 0.35 |
| Godunov everywhere | SS | 0.0043 | 0.0058 | 0.013 | 0.046 | 0.059 | 0.32 | 0.29 |
| | RR | 0.0031 | 0.0050 | 0.012 | 0.094 | 0.075 | 0.19 | 0.29 |
| | SR | 0.36 | 0.33 | 0.38 | 0.29 | 0.25 | 0.27 | 0.31 |
| | RS | 0.36 | 0.33 | 0.38 | 0.30 | 0.29 | 0.20 | 0.38 |

Where the difference is measured by $\| p_{\mathrm{EG}} - p_{\mathrm{AG}} \|_1 / \| p_{\mathrm{EG}} - p_{\mathrm{exact}} \|_1$ at $n_x = 400$. In the upper block, AG uses the same switch as EG, so that the two fluxes differ only in the intermediate state. In the lower block, AG is applied as a Godunov flux at every face.

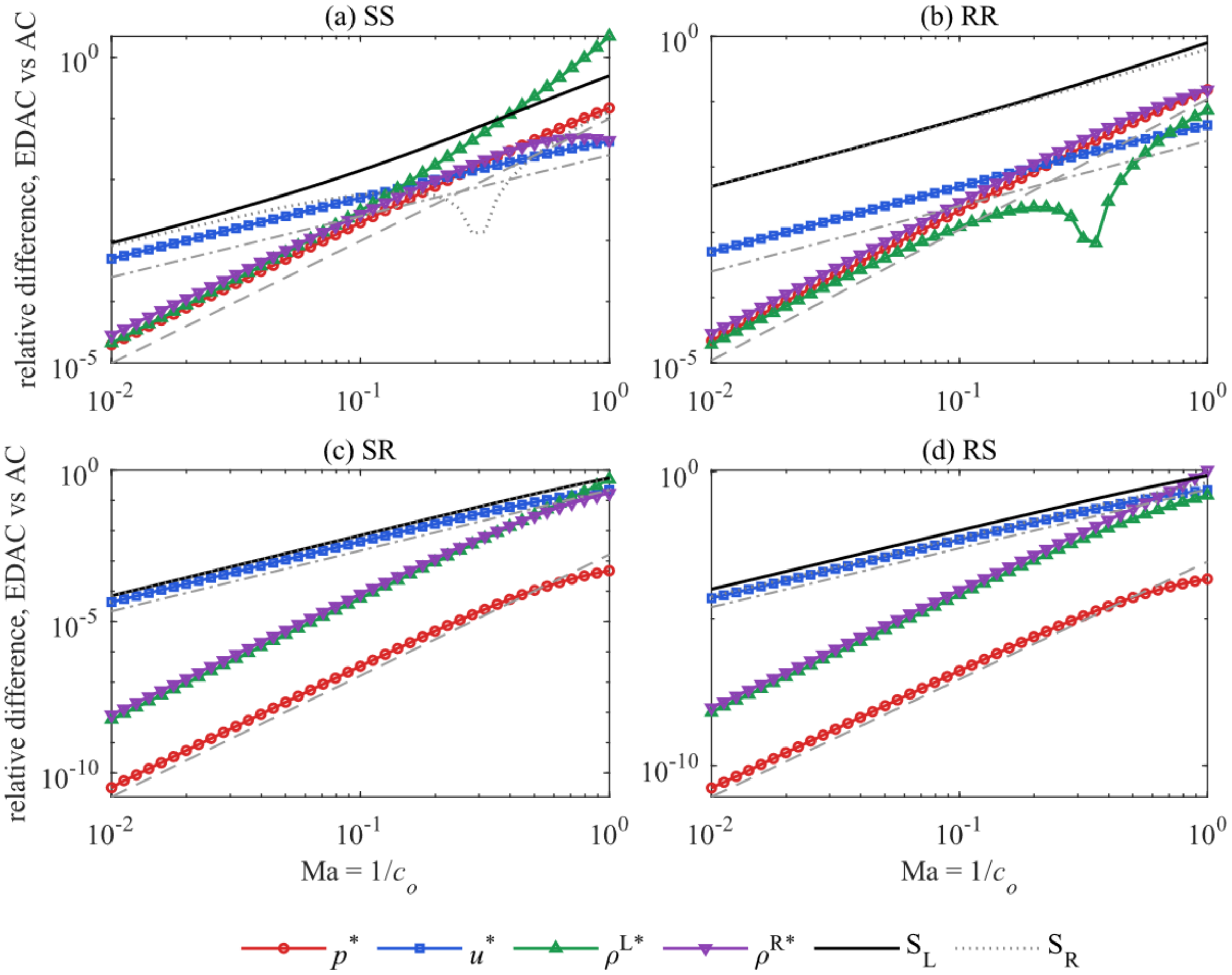

**Figure 6.** Differences between the exact EDAC and AC intermediate states against $\mathrm{Ma} = 1/c_o$ for the states of Table 9. The gray lines indicate the orders reported in Table 10. The dips in panels (a) and (b) correspond to changes in the sign of the differences. The shared legend identifies $p^*$, $u^*$, $\rho_L^*$, $\rho_R^*$, $S_L$, and $S_R$. The gray dashed and dash-dotted lines indicate the reference orders $O(\mathrm{Ma}^2)$ and $O(\mathrm{Ma})$ in the upper-row panels (SS and RR), and $O(\mathrm{Ma}^4)$ and $O(\mathrm{Ma}^2)$ in the lower-row panels (SR and RS), respectively.

## 4.4. Kovasznay example

The steady analytical solution of Kovasznay [51],

$$u = 1 - e^{\lambda x}\cos(2\pi y), v = \frac{\lambda}{2\pi} e^{\lambda x}\sin(2\pi y), p = \frac{1}{2}\left(1 - e^{2\lambda x}\right), \tag{58}$$

with $\lambda = \mathrm{Re}/2 - \sqrt{Re^2/4 + 4\pi^2}$ is divergence-free and periodic in $y$ with unit period. We take $\mathrm{Re} = 40$ on $x \in [-0.5, 1.0]$ and $y \in [0, 1]$, impose periodic boundary conditions in $y$and the analytical solution in the ghost nodes at the two $x$-boundaries, and set $\rho \equiv \rho_o$. The computation is initialized with the analytical solution so that any subsequent evolution arises solely from the pseudo-compressible formulation.

To isolate the effect of the pressure-advection term identified in the *Remark* of Sect. 3.2, the problem is solved with otherwise identical EDAC and AC discretization. The two formulations exhibit fundamentally different steady-state behavior (Table 12). The AC solution approaches a steady state and converges toward the analytical solution under mesh refinement, with rates of 3.7–4.5 on the coarsest meshes. The rate then decreases as the error approaches a mesh-independent floor near $3 \times 10^{-5}$, approximately 25 times smaller than the EDAC level. This floor originates from the pressure-diffusion term $\nu_p \partial^2 p / \partial x_j \partial x_j$, which is retained in both formulations so that the pressure-advection term remains the only difference between them. With $\nu_p = 0$, the AC error continues to decrease at rates of 4.6–4.8 on every pair of meshes, reaching $1.6 \times 10^{-6}$ at $n_x = 48$. The decreasing rates reported for AC in Table 12 therefore reflect the approach to this error floor rather than a loss of accuracy of the discretization.

In contrast, the EDAC residual remains finite and its error becomes essentially independent of mesh resolution, indicating a discrepancy of the continuous model rather than of the discretization. The divergence error exhibits the same behavior, remaining approximately $10^{-3}$ for AC while increasing from $1.4 \times 10^{-2}$ to $5.8 \times 10^{-2}$ under refinement for EDAC. Thus, refinement does not eliminate the EDAC steady-state discrepancy.

The magnitude of this discrepancy is controlled by $\mathrm{Ma}$. Figure 7(c) and Table 13 show that the EDAC error decreases from $2.4 \times 10^{-2}$ at $\mathrm{Ma} = 0.2$ to $8.1 \times 10^{-5}$ at $\mathrm{Ma} = 0.01$, with an overall convergence rate of approximately 1.9, consistent with the $O(\mathrm{Ma}^2)$ magnitude of the pressure-advection term. The AC error, by contrast, is non-monotonic in $\mathrm{Ma}$, reaching a minimum near $\mathrm{Ma} = 0.04$ before increasing again as $\mathrm{Ma}$ is reduced. This behavior reflects the low-Mach conditioning of the pressure recovery: as $c_o$ increases, the pressure is obtained from $\rho_o c_o^2$ multiplied by an increasingly small velocity divergence, amplifying numerical errors. The results therefore indicate an optimal range of artificial sound speed for AC, whereas the EDAC steady-state discrepancy decreases approximately as $\mathrm{Ma}^2$ over the range considered.

Table 12**.** Mesh-refinement results for Kovasznay flow at $\mathrm{Ma} = 0.04$.

| | $L_1(u)$ | | $L_1(v)$ | | $L_1(p)$ | | $\max\lvert\nabla \cdot \boldsymbol{u}\rvert$ |
| --- | --- | --- | --- | --- | --- | --- | --- |
| $n_x$ | error | order | error | order | error | order | |
| EDAC | | | | | | | |
| 16 | 9.87E-04 | – | 3.20E-04 | – | 5.55E-03 | – | 1.44E-02 |
| 24 | 8.97E-04 | 0.24 | 3.10E-04 | 0.08 | 4.27E-03 | 0.65 | 2.14E-02 |
| 32 | 8.64E-04 | 0.13 | 3.20E-04 | −0.12 | 3.54E-03 | 0.66 | 3.07E-02 |
| 48 | 8.71E-04 | −0.02 | 3.51E-04 | −0.22 | 2.96E-03 | 0.44 | 5.75E-02 |
| AC | | | | | | | |
| 16 | 3.01E-04 | – | 1.07E-04 | – | 1.48E-03 | – | 1.33E-03 |
| 24 | 6.64E-05 | 3.73 | 2.01E-05 | 4.12 | 2.35E-04 | 4.53 | 8.04E-04 |
| 32 | 3.95E-05 | 1.81 | 9.15E-06 | 2.74 | 1.02E-04 | 2.91 | 9.73E-04 |
| 48 | 3.39E-05 | 0.38 | 5.84E-06 | 1.11 | 6.06E-05 | 1.28 | 1.32E-03 |

where the last column reports the maximum pointwise divergence of the converged field.

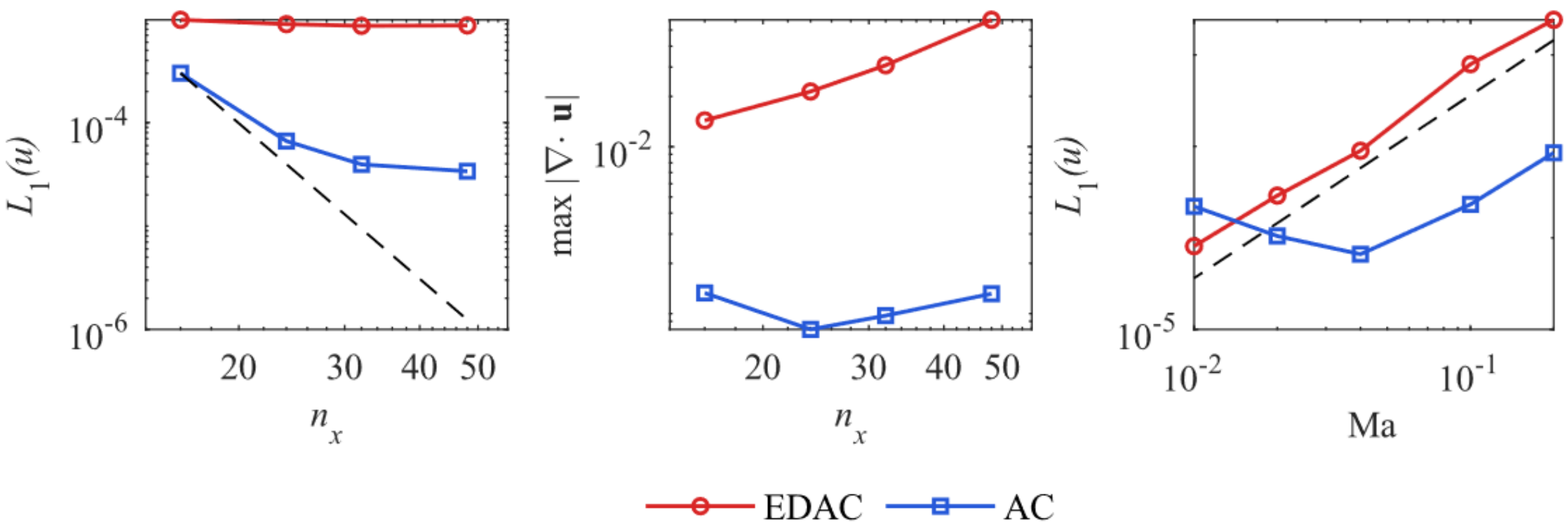

**Figure 7.** Kovasznay flow. Left: Mesh refinement at $\mathrm{Ma} = 0.04$; the EDAC error approaches a model-dependent floor, whereas the AC error continues to decrease under refinement. Middle: Maximum pointwise divergence under mesh refinement. Right: Steady-state error against $\mathrm{Ma}$ at $n_x = 24$. The left and right panels show the $L_1(u)$ error in the streamwise velocity component, while the middle panel shows $\max|\nabla \cdot \boldsymbol{u}|$, with $\boldsymbol{u} = (u, v)$. Red circles and blue squares denote EDAC and AC, respectively. The black dashed lines indicate the reference orders $O(h^5)$ in the left panel and $O(\mathrm{Ma}^2)$ in the right panel.

Table 13. Steady-state error against the Mach number for Kovasznay flow at $n_x = 24$.

| | | $\mathrm{Ma} = 0.2$ | 0.1 | 0.04 | 0.02 | 0.01 |
| --- | --- | --- | --- | --- | --- | --- |
| $L_1(u)$ | EDAC | 2.42E-02 | 7.92E-03 | 8.97E-04 | 2.90E-04 | 8.11E-05 |
| | AC | 8.51E-04 | 2.33E-04 | 6.64E-05 | 1.05E-04 | 2.21E-04 |
| $\max\lvert\nabla \cdot \boldsymbol{u}\rvert$ | EDAC | 4.14E-01 | 1.14E-01 | 2.14E-02 | 2.20E-02 | 1.86E-03 |
| | AC | 1.16E-02 | 3.66E-03 | 8.04E-04 | 3.95E-04 | 2.79E-04 |

## 4.5. Rayleigh–Taylor instability

The first multidimensional test considers the Rayleigh–Taylor instability between two fluids of densities 3 and 1. Adding gravity to Eq. (9) gives

$$
\begin{cases}
\dfrac{\partial p}{\partial t} + \dfrac{\partial (p u_j)}{\partial x_j} + c_o^2 \rho_o \dfrac{\partial u_j}{\partial x_j} = \nu_p \dfrac{\partial^2 p}{\partial x_j \partial x_j}, \\
\dfrac{\partial \rho}{\partial t} + \dfrac{\partial (\rho u_j)}{\partial x_j} = 0, \\
\dfrac{\partial (\rho u_i)}{\partial t} + \dfrac{\partial (\rho u_i u_j)}{\partial x_j} + \dfrac{\partial p}{\partial x_i} = \dfrac{\partial \tau_{ij}}{\partial x_j} - \rho g \delta_{i2},
\end{cases}
\tag{59}
$$

where $g$ is the gravitational acceleration and $\delta_{ij}$ is the Kronecker delta. We follow the configuration of Tryggvason [52] and Guermond and Salgado [9]. Time is reported using Tryggvason's scale, $t_T = t\sqrt{Atg/d}$, as also used in [9,20,52]. For $At = 1/2$, this is related to the scale $t\sqrt{g/d}$ used elsewhere in this paper by $t_T = t/\sqrt{2}$. The domain is $[-d/2, d/2] \times [-2d, 2d]$, with $d = 1$, periodic boundary conditions in $x$, and no-slip conditions at the top and bottom. The heavy fluid, $\rho_2 = 3$, lies above the perturbed interface $y_{\text{itf}}(x) = -0.1d\cos(2\pi x/d)$, and the light fluid, $\rho_1 = 1$, below it, giving $At = (\rho_2 - \rho_1)/(\rho_2 + \rho_1) = 1/2$. With $g = 1$, the Reynolds number is $\text{Re} = \rho_1\sqrt{gd^3}/\mu = 1000$. The interface is initialized using a hyperbolic-tangent profile of thickness $2\Delta y$, and the initial pressure is obtained from $\partial p/\partial y = -\rho g$ to approximate hydrostatic balance. At the walls, the density is mirrored, the velocity is reversed, and the pressure is shifted consistently with the hydrostatic pressure gradient. The reference computation uses a $512 \times 2048$ mesh, $c_o = 25$ ($\text{Ma} = 0.04$), and the positivity-preserving limiter of Sect. 3.3. Mesh dependence is examined separately in Appendix A.

Figure 8 shows the density field at the six times reported by Bassi et al. [20]. The heavy-fluid spike descends at $x = 0$, while the light-fluid bubble rises near $x = \pm d/2$. The spike develops the characteristic mushroom structure and Kelvin–Helmholtz roll-up, followed by secondary vortical structures at later times. The resulting evolution closely follows the sequence reported in [20], and the spike reaches $y = -1.12$ at $t_T = 2.5$, consistent with the reference solutions of [9,20]. Throughout the computation, symmetry about $x = 0$ is preserved. Table 14 further shows that the total mass is conserved to $7 \times 10^{-12}$ over approximately $1.2 \times 10^5$ time steps. The density remains within $[0.994, 3.045]$ through $t_T = 1.75$, after which moderate interface undershoots appear as the secondary roll-ups develop.

The sensitivity to the artificial Mach number is examined by repeating the computation at $\mathrm{Ma} = 0.02$, $0.1$, $0.2$, and $0.4$, with all other parameters unchanged (Figs. 9 and 10). Over $0.04 \leq \mathrm{Ma} \leq 0.2$, the large-scale evolution is nearly unchanged: the spike and bubble positions remain within 0.02 of those obtained at $\mathrm{Ma} = 0.04$ at all recorded times. The computational cost, however, decreases substantially as $\mathrm{Ma}$ increases because the time step is constrained by the pseudo-acoustic speed. The $\mathrm{Ma} = 0.04$, $0.1$, and $0.2$ calculations require approximately $1.22 \times 10^5$, $5.4 \times 10^4$, and $3.2 \times 10^4$ time steps, respectively. At $\mathrm{Ma} = 0.4$, the solution changes appreciably: $c_o = 2.5$ becomes comparable to the flow velocity, substantial density variations develop, and the bubble position differs noticeably from the lower-$\mathrm{Ma}$ solutions. Thus, $\mathrm{Ma} = 0.1$ remains within the pseudo-compressible regime for this problem, whereas $\mathrm{Ma} = 0.4$ does not.

Reducing $\mathrm{Ma}$ below 0.04 does not produce a correspondingly improved solution. At $\mathrm{Ma} = 0.02$, the large-scale bubble motion remains close to the $\mathrm{Ma} = 0.04$ result, but additional small-scale interfacial structures develop and the spike position diverges at later times. This difference is strongly mesh dependent: on the $128 \times 512$ mesh, where the secondary roll-up is unresolved, the $\mathrm{Ma} = 0.02$ and $0.04$ solutions remain within one to two cells through $t_T = 1.75$, whereas their spike positions differ substantially on the $512 \times 2048$ mesh. As shown in Appendix A, these fine-scale interfacial structures are themselves sensitive to mesh refinement. The discrepancy at small $\mathrm{Ma}$ should therefore not be interpreted as convergence toward a different large-scale solution. For the present problem, reducing $\mathrm{Ma}$ below 0.04 provides no clear accuracy benefit while substantially increasing the computational cost.

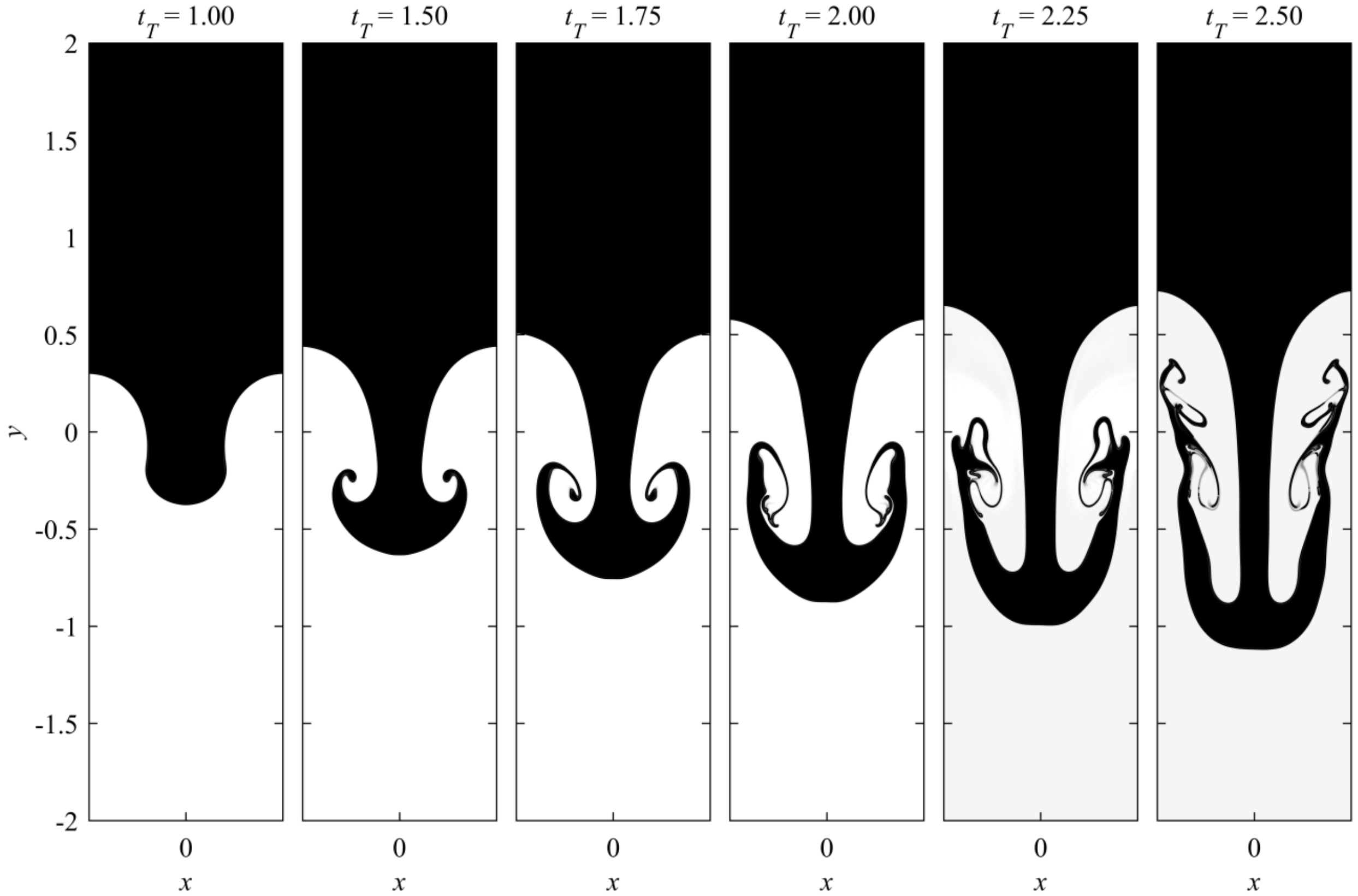

**Figure 8.** Rayleigh–Taylor instability at $At = 1/2$ and $\mathrm{Re} = 1000$, computed on a $512 \times 2048$ mesh. Density field; the solid line denotes the $\rho = 2$ contour. Time is expressed on Tryggvason’s scale, so that the frames correspond directly to those of [9,20,52].

Table 14. Interface positions, density bounds, and mass conservation for the Rayleigh–Taylor instability.

| $t_T$ | spike $y$ | bubble $y$ | min $\rho$ | max $\rho$ | mass drift |
| --- | --- | --- | --- | --- | --- |
| 1.00 | −0.374 | 0.302 | 0.99863 | 3.00379 | 1.8E-13 |
| 1.50 | −0.632 | 0.442 | 0.99439 | 3.00554 | 4.0E-12 |
| 1.75 | −0.753 | 0.511 | 0.99452 | 3.04470 | 5.1E-12 |
| 2.00 | −0.872 | 0.581 | 0.94769 | 3.00989 | 4.1E-12 |
| 2.25 | −0.991 | 0.651 | 0.91329 | 3.02561 | 7.0E-12 |
| 2.50 | −1.116 | 0.728 | 0.90649 | 3.06590 | −6.7e-13 |

where the positions of the descending spike tip ($x = 0$) and rising bubble ($x = \pm d/2$) are determined from the $\rho = 2$ crossing. Time is expressed on Tryggvason’s scale, $t_T = t\sqrt{Atg/d}$.

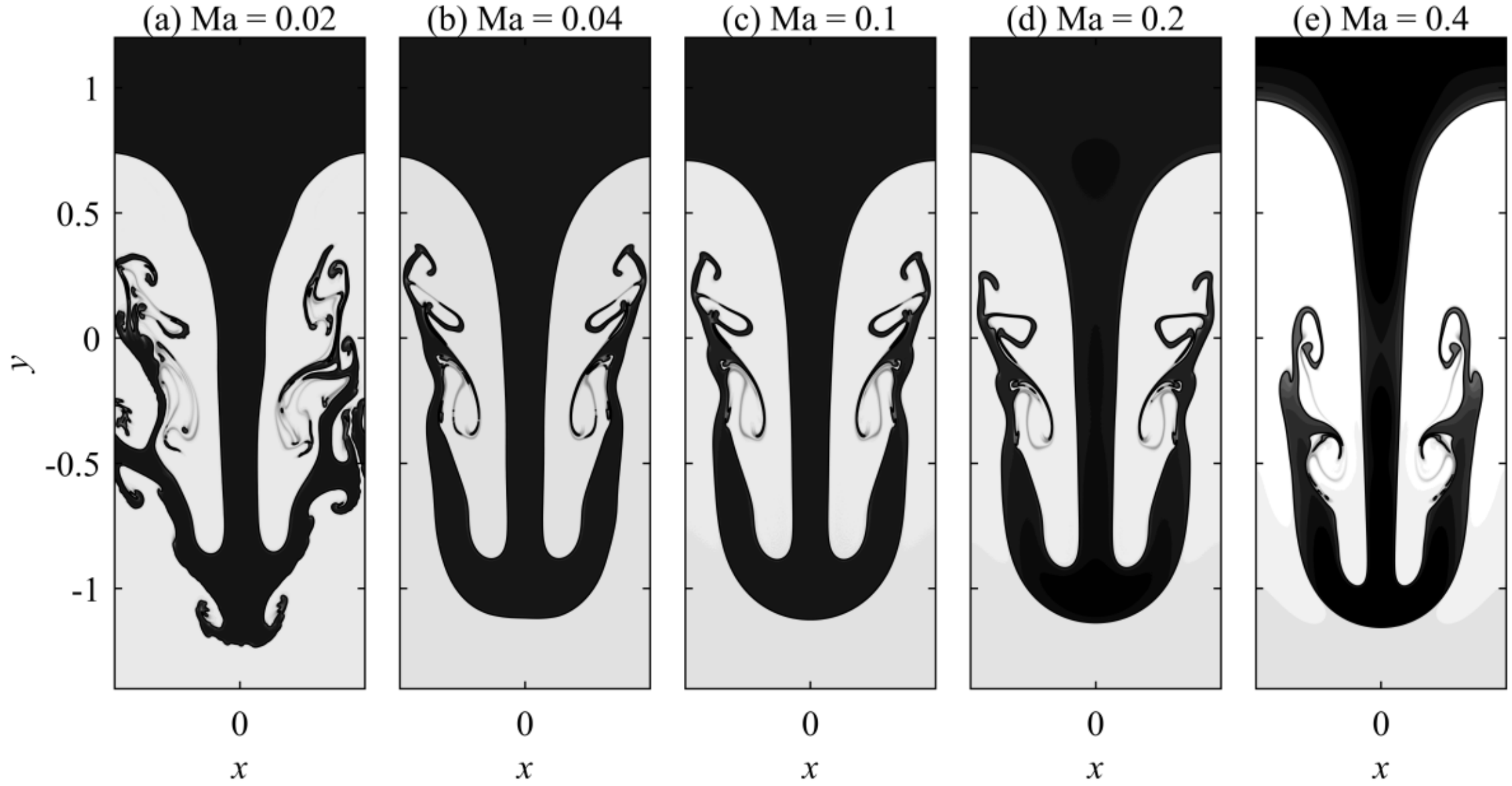

**Figure 9.** Rayleigh–Taylor instability at $t_T = 2.5$ for five Mach numbers, computed on a $512 \times 2048$ mesh with $c_o = 1/\mathrm{Ma}$. Density field with the $\rho = 2$ contour. The $\mathrm{Ma} = 0.04$ result is the same as that shown in Fig. 8.

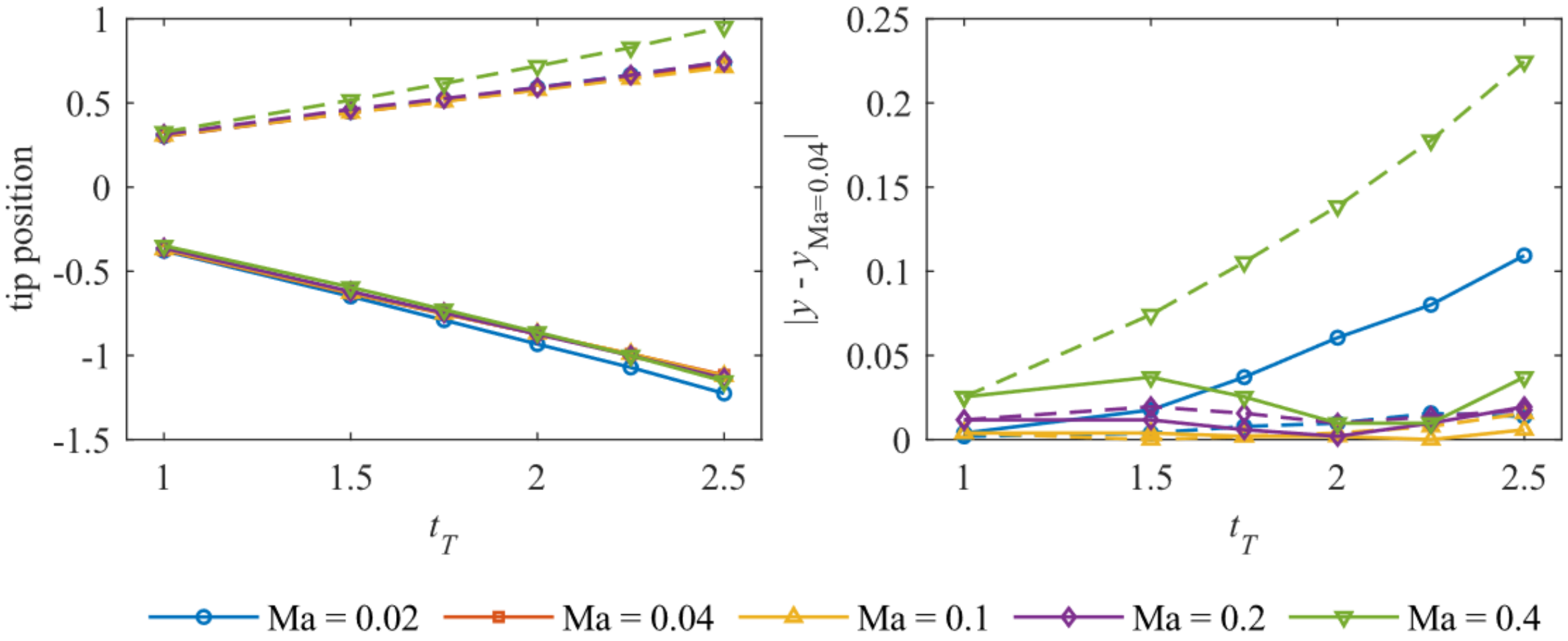

**Figure 10.** Rayleigh–Taylor instability at five Mach numbers. Left: Spike and bubble positions against time; Right: their deviations from the $\mathrm{Ma} = 0.04$ solution. Each tip is identified from the first $\rho = 2$ crossing along the corresponding vertical column, except for the $\mathrm{Ma} = 0.02$ case at $t_T = 2.5$, where detached fragments of heavy fluid below the bubble are excluded from the tip detection. Solid and dashed lines denote the spike and bubble positions, respectively, while colors and symbols distinguish the Mach numbers, as indicated in the shared legend.

## 4.6. Dam break

We next consider the collapse of a liquid column on a dry horizontal plane, following the experiments of Martin et al. [53] and the two-phase benchmarks of Bhat and Mandal [54] and Kelecy and Pletcher [26].

Eq. (59) is solved with lengths scaled by the initial column width $a$ and velocities by $\sqrt{ga}$. The column initially occupies $[0, a] \times [0, 2a]$ within a tank $[0, 5a] \times [0, 3a]$, with free-slip boundary conditions at all walls. The initial pressure is hydrostatic, the interface is smoothed over $1.5\Delta x$, and the air–water density ratio is $\rho_w/\rho_a = 1000$. The reference computation uses an $800 \times 480$ mesh and $c_o = 25$, corresponding to $\mathrm{Ma} = 0.04$. Mesh dependence is examined separately in Appendix A.

This test is particularly demanding for the pseudo-compressible formulation because the light phase determines the acoustic time-step restriction. The characteristic acoustic speed scales as $\alpha \simeq c_o\sqrt{\rho_o/\rho}$, so that the maximum acoustic speed increases as the square root of the density ratio. At $\rho_w/\rho_a = 1000$, the acoustic speed is approximately 791 in the gas and 25 in the liquid. The computation to $T = 4.24$ requires $1.34 \times 10^6$ time steps, compared with $3.09 \times 10^5$ at a density ratio of 100. The resulting factor of 4.3 is somewhat larger than the $\sqrt{10}$ increase expected from the acoustic-speed ratio alone, demonstrating the substantial computational cost associated with large density ratios in the pseudo-compressible pressure equation.

Figure 11 shows the evolution of the collapsing column. The liquid falls under gravity and forms a surge along the dry bed, which reaches the downstream wall at approximately $T = 4.2$. Table 15 reports the nondimensional surge-front position $Z = x_f/a$ and residual column height $H = y_w/a$. The front accelerates from rest and subsequently approaches an approximately constant propagation speed, while the residual column height decreases monotonically. As shown in Fig. 12, both quantities follow the experimental measurements of Martin et al. [53]. The computed front remains behind the shallow-water prediction $Z = 1 + 2T$, which assumes hydrostatic pressure and instantaneous release and therefore does not represent the strongly non-hydrostatic initial collapse.

Mass is conserved to within $3 \times 10^{-9}$ while the surge remains clear of the downstream wall. The error increases to approximately $2 \times 10^{-7}$ when the surge first reaches the wall, suggesting a contribution from the boundary treatment. The density remains positive throughout the computation despite the density ratio of 1000.

To assess the influence of the gas density, the calculation is repeated with $\rho_w/\rho_a = 100$ (Fig. 13). The two solutions remain nearly identical over the collapsing column and most of the free surface but differ near the advancing tip, where the gas must be displaced by the liquid. The difference in front position increases from $0.006a$ at $T = 0.71$ to $0.150a$ at $T = 3.54$, while the terminal front speed increases from approximately 1.44 at a density ratio of 100 to 1.51 at 1000. This difference is substantially larger than the mesh dependence of the density-ratio-1000 solution, for which the $800 \times 480$ and $400 \times 240$ front positions differ by at most $0.0032a$. The comparison therefore indicates that the gas density can measurably affect the surge-front dynamics and that a reduced density ratio may underestimate the front speed.

Finally, the air–water calculation is repeated at $\mathrm{Ma} = 0.1$, with all other parameters unchanged. The surge-front position remains within one cell of the $\mathrm{Ma} = 0.04$ result at every recorded time, and the residual column height differs by at most two cells. Increasing $\mathrm{Ma}$ from 0.04 to 0.1 reduces the maximum pseudo-acoustic speed in the gas from approximately 791 to 316 and decreases the number of time steps from $1.34 \times 10^6$ to $5.8 \times 10^5$. Thus, for this problem, $\mathrm{Ma} = 0.1$ reproduces the $\mathrm{Ma} = 0.04$ solution at less than half the time-step count.

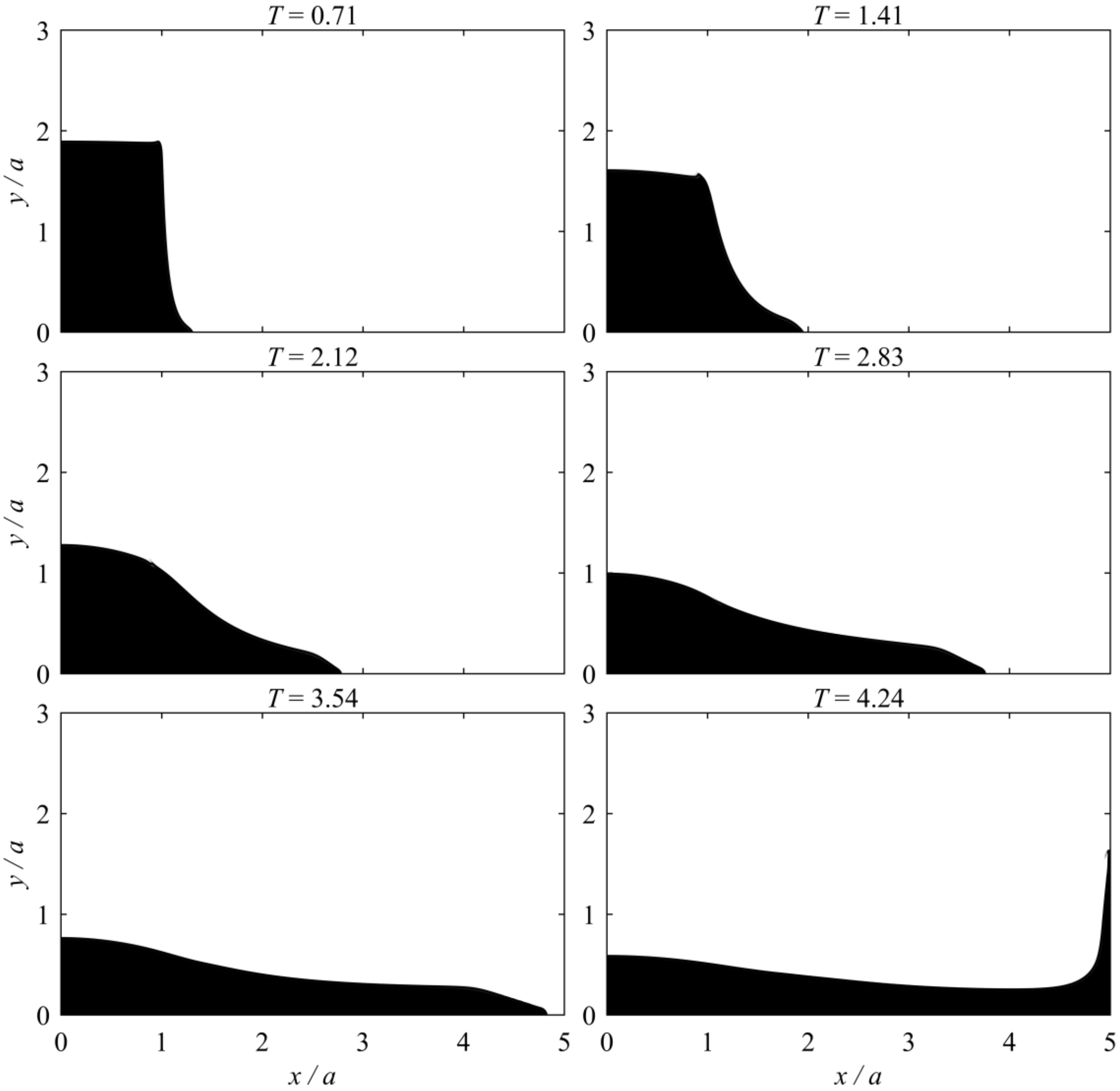

**Figure 11.** Dam-break flow at $\rho_w/\rho_a = 1000$, computed on an $800 \times 480$ mesh. Density field; the solid line denotes the mid-density contour. Time is normalized as $T = t\sqrt{2g/a}$.

Table 15. Interface position, residual column height, density bound, and mass conservation for the dam-break flow.

| $T = t\sqrt{2g/a}$ | $Z$ | $H$ | $\mathrm{d}Z/\mathrm{d}T$ | $\min \rho$ | mass drift |
| --- | --- | --- | --- | --- | --- |
| 0.707 | 1.297 | 1.891 | – | 8.099E-04 | 6.8E-10 |
| 1.414 | 1.941 | 1.603 | 0.91 | 6.404E-04 | 1.1E-09 |
| 2.121 | 2.778 | 1.272 | 1.18 | 3.877E-04 | 1.7E-09 |
| 2.828 | 3.753 | 0.991 | 1.38 | 3.603E-04 | 2.2E-09 |
| 3.536 | 4.822 | 0.759 | 1.51 | 3.806E-04 | 3.0E-09 |
| 4.243 | 4.997 | 0.584 | – | 4.553E-04 | 2.2E-07 |

where $\rho_w/\rho_a = 1000$ and the computation is performed on an $800 \times 480$ mesh. The last row is affected by interaction with the far wall.

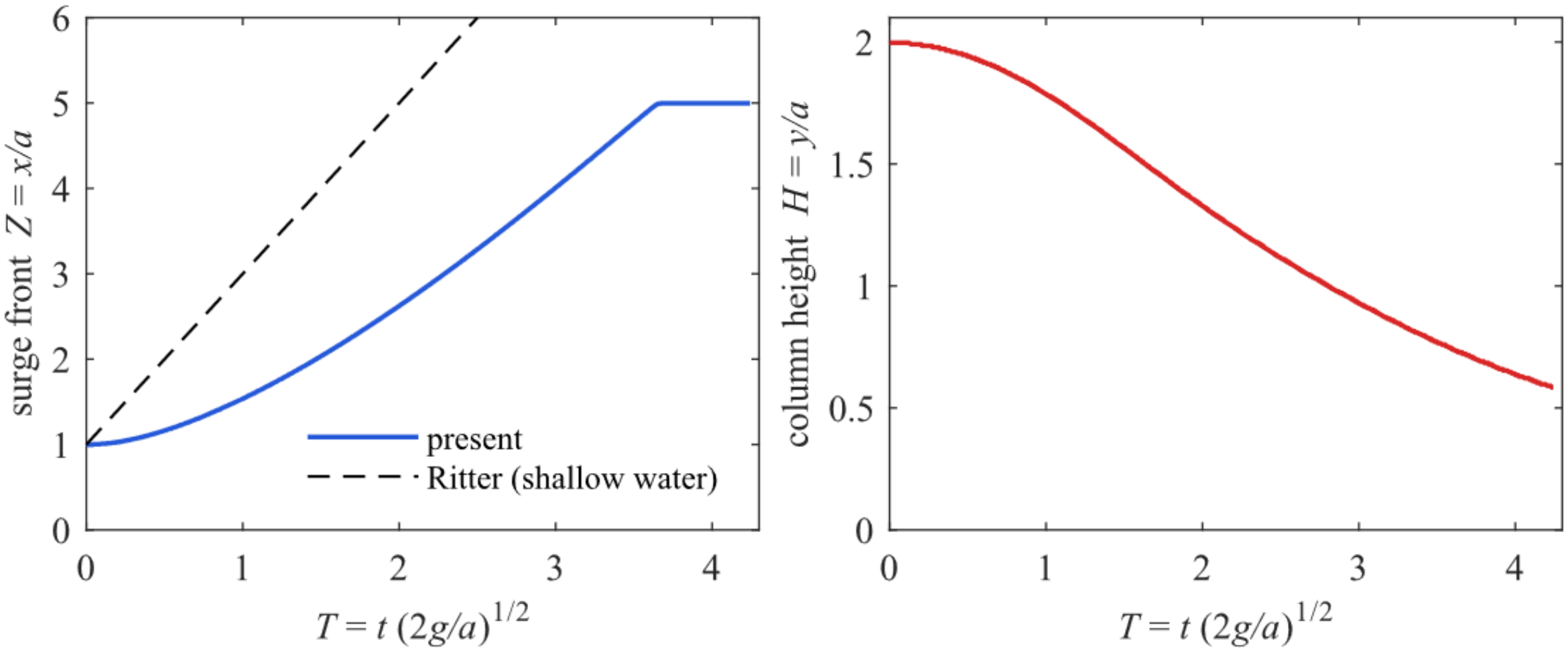

**Figure 12.** Dam-break flow at $\rho_w/\rho_a = 1000$, computed on an $800 \times 480$ mesh. Surge-front position and residual column height against $T = t\sqrt{2g/a}$. The dashed line denotes the shallow-water (Ritter) solution for the surge front, $Z = 1 + 2T$. The left and right panels show the surge-front position and residual column height, respectively.

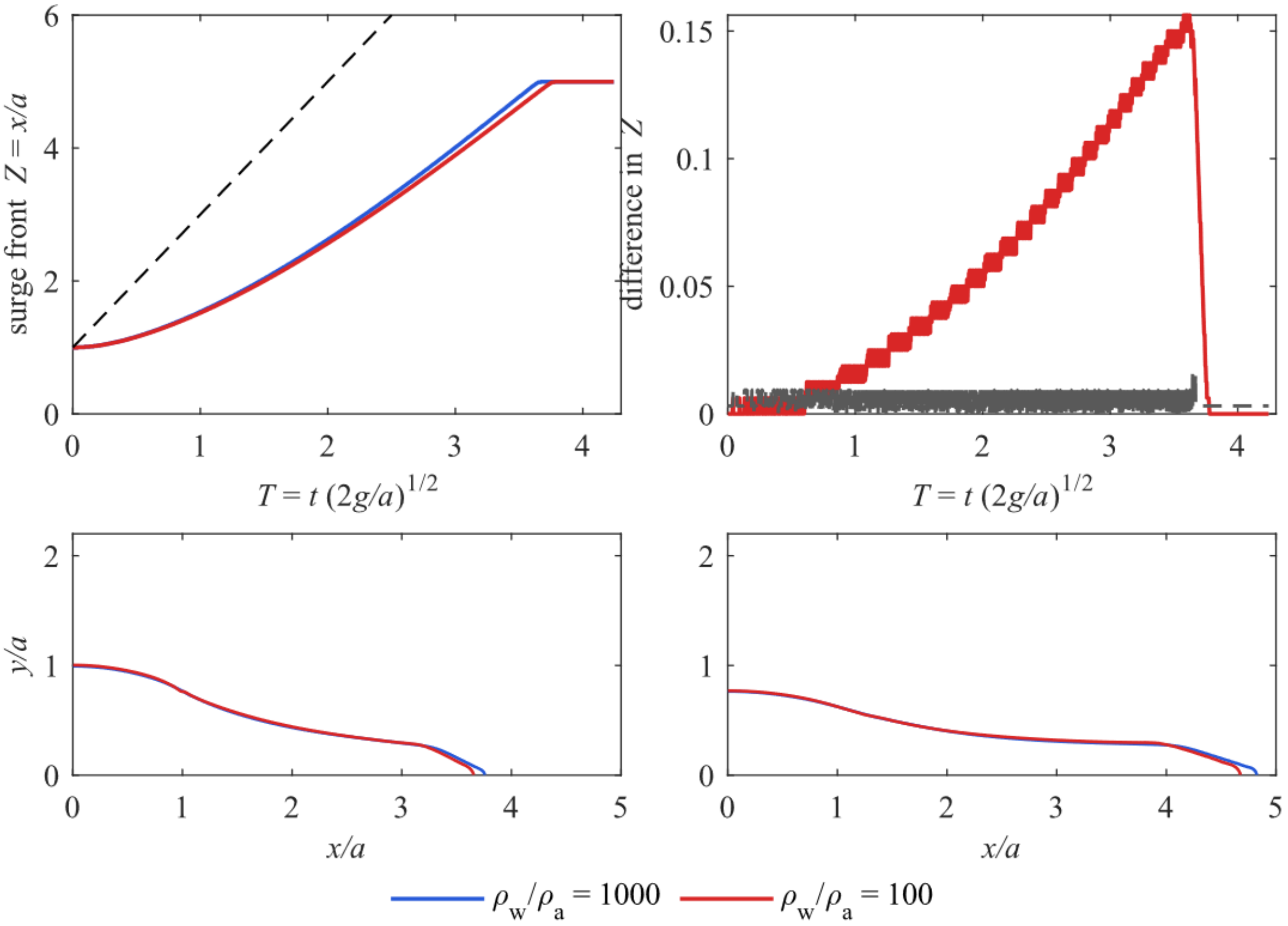

**Figure 13.** Effect of the density ratio, computed on an $800 \times 480$ mesh. Top left: surge-front positions for $\rho_w/\rho_a = 1000$ and 100, together with the Ritter solution. Top right: difference between the surge-front positions at the two density ratios, compared with the mesh error of the $\rho_w/\rho_a = 1000$ calculation. Bottom: mid-density contours for both density ratios at $T = 2.83$ and $T = 3.54$. The black dashed line in the top-left panel denotes the Ritter front, while the gray dashed line in the top-right panel indicates the difference relative to the $400 \times 240$ calculation at $\rho_w/\rho_a = 1000$. Blue and red curves represent density ratios of 1000 and 100, respectively. The bottom-left and bottom-right panels show the results at $T = 2.83$ and $T = 3.54$, respectively.

## 4.7. Water surface waves

To verify the dispersive behavior of a free surface under gravity, we consider a finite-amplitude standing wave in a closed tank and compare its period with linear theory, following Tadjbakhsh and Keller [55] and Raad et al. [56]. The tank is $[0, 1] \times [0, 1.5]$, with free-slip walls, a still-water depth $h = 1$, and a gas layer of depth $H = 0.5$. The first sloshing mode, $k = \pi$, is initialized at its crest as

$$\eta(x, t = 0) = h + A\cos(kx),\ u(x, y, t = 0) = v(x, y, t = 0) = 0, \tag{60}$$

with hydrostatic pressure. We take $\rho_w/\rho_a = 100$, $g = 1$, $\mathrm{Re} = 2000$, and $c_o = 10$, corresponding to $\mathrm{Ma} = 0.1$. The surface elevation at $x = 0$ is recorded, and the period is determined from two successive downward zero crossings of $\eta - \langle\eta\rangle$, with each crossing located by linear interpolation.

Because the gas density is finite, the appropriate reference is the two-fluid dispersion relation rather than the conventional free-surface result $\omega_o^2 = gk\tanh(kh)$. For two superposed layers of finite depth,

$$\omega^2 = \frac{gk(\rho_w - \rho_a)}{\rho_w\coth(kh) + \rho_a\coth(kH)}. \tag{61}$$

For the present parameters, the two-fluid linear theory gives a period of $T_{2f} = 3.58876$, whereas the free-surface linear theory, which neglects the inertia of the gas phase, gives $T_{\mathrm{free}} = 3.55153$. The finite-density gas therefore increases the linear period by $1.05\%$, which is comparable to the differences examined below and cannot be neglected.

Figure 14 shows the surface-elevation histories, and Table 16 compares the measured periods with the two-fluid linear prediction. At fixed amplitude, the discrepancy decreases under mesh refinement, from $0.86\%$ to $0.64\%$ for $A = 0.05$ and from $1.57\%$ to $1.45\%$ for $A = 0.10$. Extrapolation to zero amplitude reduces the residual numerical offset from $0.62\%$ at $n_x = 40$ to $0.36\%$ at $n_x = 60$. The remaining slow convergence is associated primarily with the diffuse representation of the interface rather than with the high-order discretization in the smooth regions.

At fixed resolution, the period increases systematically with amplitude. A linear fit against $(Ak)^2$ gives slopes of $9.6\%$ and $11.0\%$ per unit $(Ak)^2$ for $n_x = 40$ and 60, respectively, showing a similar amplitude-dependent trend on both meshes, with the fitted coefficient increasing toward the theoretical value under refinement. The third-order theory of Tadjbakhsh and Keller [55] predicts a coefficient of 12.41% per unit $(Ak)^2$ at $kh = \pi$. The computed coefficients recover 78% and 89% of the theoretical value on the two meshes, respectively, approaching the theoretical prediction under refinement. At $Ak = 0.314$, the computed period exceeds the linear prediction by $1.45\%$.

The standing-wave test therefore verifies not only the stability of the interface but also its dispersive dynamics: the computed period approaches the two-fluid linear prediction under refinement and exhibits the expected finite-amplitude correction. The total mass drift remains below $1.4 \times 10^{-6}$ throughout the simulation, while the minimum density remains close to its initial gas-phase value.

Table 16**.** Computed periods for the standing-wave problem.

| $A$ | $(Ak)^2$ | $n_x$ | $T$ | $(T - T_{2f})/T_{2f}$ | mass drift |
| --- | --- | --- | --- | --- | --- |
| 0.05 | 0.0247 | 40 | 3.61949 | 0.86% | −4.0e-7 |
| 0.05 | 0.0247 | 60 | 3.61158 | 0.64% | 8.4E-12 |
| 0.1 | 0.0987 | 40 | 3.64507 | 1.57% | −3.3e-7 |
| 0.1 | 0.0987 | 60 | 3.64084 | 1.45% | −1.4e-6 |

where the two-fluid linear prediction is $T_{2f} = 3.58876$ from Eq. (61). The free-surface prediction, $T_{\text{free}} = 3.55153$, is included for reference.

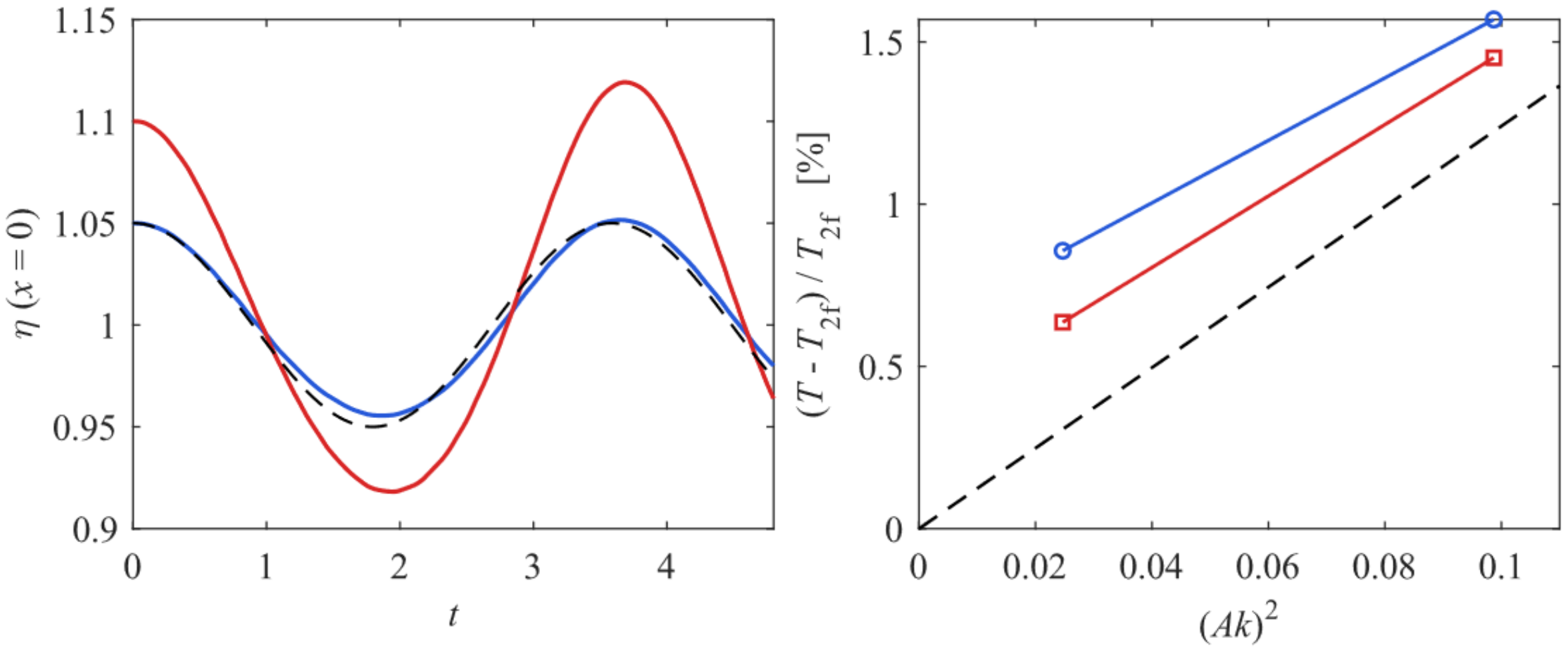

**Figure 14.** Standing wave at $kh = \pi$ and $\rho_w/\rho_a = 100$. Left: Surface elevation at $x = 0$ for the two amplitudes at $n_x = 60$; the blue and red solid curves correspond to $A = 0.05$ and $A = 0.10$, respectively, while the black dashed curve represents the linear two-fluid reference, $\eta = 1 + 0.05\cos(2\pi t/T_{2f})$. Right: Departure of the computed period from the linear prediction as a function of the squared steepness, with the third-order prediction $0.1241(Ak)^2$ of [55] shown by the dashed line. Blue circles and red squares denote $n_x = 40$ and $n_x = 60$, respectively. The computed slope approaches the theoretical value under mesh refinement, while the nonzero intercept is associated with the diffuse interface.

## 4.8. Droplet splash

The final free-surface test considers the impact of a liquid drop on a pool of the same liquid, following the configuration of Puckett et al. [57]. Lengths are scaled by the drop diameter $D$, and the computational domain is $[-2D, 2D] \times [0, 4D]$, with periodic lateral boundaries and free-slip conditions at the top and bottom. The pool depth is $1.5D$. The reference computation uses a $768 \times 768$ mesh, corresponding to 192 cells across the drop diameter, with $\rho_w/\rho_a = 100$, $\mathrm{Re} = 1000$, and $c_o = 10$ ($\mathrm{Ma} = 0.1$). The mesh dependence is examined in Appendix A.

A preliminary calculation released the drop from rest at a height $D$ above the pool. The free-fall stage was reproduced accurately, but the computation failed shortly before impact, when the gas film separating the drop and pool had thinned to approximately three grid cells. At this stage, the horizontal velocity within the gas layer reached approximately 2.5, while the density remained positive and $p + \rho_o c_o^2$ remained well behaved. These observations suggest that insufficient resolution of the thinning gas film contributes to the failure. Since the present test focuses on the impact dynamics rather than the preceding gas-film drainage, the reference calculation is initialized with the drop in contact with the pool and an impact velocity $U = 1.5\sqrt{gD}$.

Figure 15 shows the resulting evolution. Following impact, the drop merges with the pool and forms a crater, while the displaced liquid spreads outward as a lamella and subsequently develops into a crown. The computation remains stable throughout the reported interval: the minimum density is $9.0 \times 10^{-3}$, compared with the initial gas density of $10^{-2}$, and the absolute mass drift is below $5.3 \times 10^{-9}$ at all recorded times.

Two limitations are evident. First, the crown reaches the periodic lateral boundary at approximately $t = 0.8$, so the later evolution is influenced by the finite domain. Second, the interface progressively thickens as the calculation proceeds. This behavior results from numerical diffusion in the density-transport equation and, as discussed in the Conclusions, limits the applicability of the present formulation to long-time immiscible two-phase flows.

*Remark*. The unresolved gas-film dynamics preceding impact could be addressed by locally refining the region between the approaching interfaces, for example using adaptive mesh refinement to maintain sufficient resolution across the thinning film. For simulations extending to physical film rupture and coalescence, such refinement may be combined with an appropriate rupture or coalescence model once the film thickness approaches the grid or subgrid scale. These extensions concern the detailed dynamics of thin-film drainage rather than the impact and post-impact behavior considered here and are therefore beyond the scope of the present study; they are left for future work.

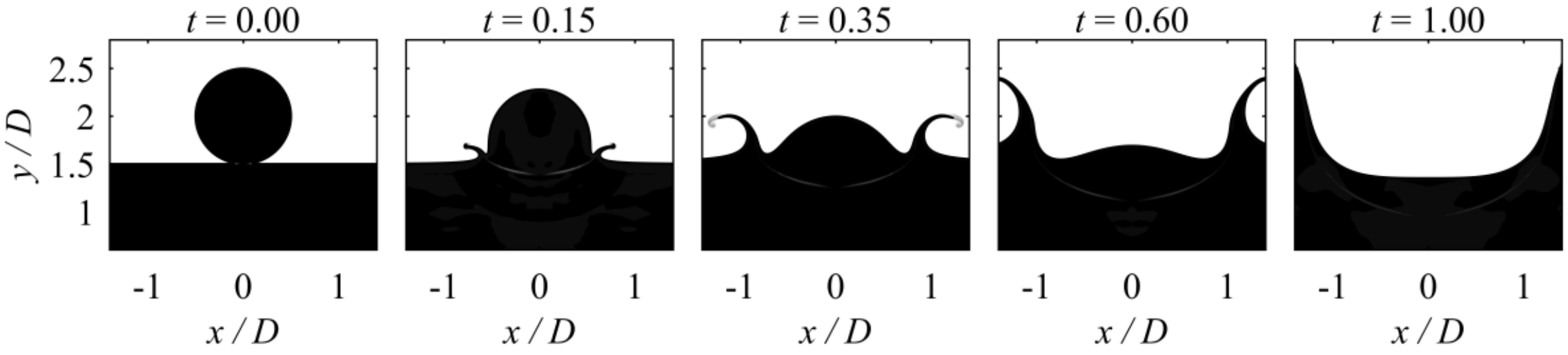

**Figure 15.** Droplet splash at $\rho_w/\rho_a = 100$ and $Re = 1000$, computed on a $768 \times 768$ mesh with an impact velocity of $1.5\sqrt{gD}$. Density field; the solid line denotes the mid-density contour.

## 4.9. Comparison of the numerical fluxes in two dimensions

The five fluxes of Table 2 were compared for each of the preceding examples by varying only the numerical flux, while keeping the reconstruction, limiter, viscous treatment, and time integration fixed. Table 17 reports one diagnostic for each case. When the diagnostic is an interface position, the five fluxes give similar results: the crater reaches $y = 1.115$ with all five fluxes, the surge-front positions differ by at most two cells, and the Rayleigh–Taylor spike positions span five cells at $t_T = 2.5$.

Agreement in the interface position does not, however, imply comparable resolution of the interface. Figure 16 shows the density field from each calculation at the times of Table 17. The contact-resolving fluxes maintain an interface thickness of five to six cells in all three cases, whereas LLF spreads the interface over nine to thirteen cells and GLF over ten to twenty-two cells, the latter exceeding three times the thickness obtained with EG. These differences are also evident in the resolved interfacial structures. In the Rayleigh–Taylor case, the entrained filaments of the Kelvin–Helmholtz roll-up remain distinct with EG, AG, and HLLC but are diffused into a broader band by the two Lax–Friedrichs fluxes. In the dam-break case, GLF produces a substantially more diffuse surge tip. The quantitative diagnostics exhibit the same grouping. In the Kovasznay flow, the contact-resolving fluxes yield velocity errors approximately three times smaller than those of the Lax–Friedrichs fluxes. In the standing-wave problem, where the diagnostic is the oscillation period rather than an interface position, EG, AG, and HLLC agree to within 0.1% of one another, whereas LLF and GLF differ from the two-fluid linear period by 3.5% and 6.0%, respectively.

Table 18 reports the computational cost of one A-WENO stage. With the interface switch employed in the present formulation, the exact Godunov flux is the least expensive of the three contact-resolving fluxes in two dimensions, reversing the one-dimensional ordering of Sect. 4.2. This reversal results from the interface switch: EG solves a Riemann problem only at faces where the interface jump exceeds $\varepsilon_J$, whereas AG and HLLC evaluate their closed-form intermediate states at every face. Setting $\varepsilon_J = 0$, so that a Riemann problem is solved at every face, restores the expected ordering. On the $800 \times 480$ mesh, the cost of EG then increases by a factor of nine, from 686 to 6291 ms, more than seven times the cost of AG. The computational saving reported in Sect. 4.2 therefore applies to the evaluation of an individual numerical flux; in a complete two-dimensional calculation, the interface switch has a greater influence on the overall cost than the availability of a closed-form intermediate state.

The device timings reported in Table 18 are nearly independent of mesh size. For the four closed-form fluxes, the device outperforms the processor between $2.4 \times 10^4$ and $9.6 \times 10^4$ nodes, whereas for the exact solver it is already faster at $2.4 \times 10^4$ nodes. At $3.8 \times 10^5$ nodes, the device provides at least an order-of-magnitude speedup for every flux. The largest acceleration is obtained for the unswitched exact solver, for which the iterative Riemann solution is evaluated at every face.

Table 17. Comparison of the five numerical fluxes of Table 2 for the two-dimensional examples.

| flux | $L_1(u)$ | RT spike | dam break $Z$ | standing wave | Interface (cells) |
| --- | --- | --- | --- | --- | --- |
| EG | 8.97E-04 | −1.106 | 4.638 | 1.45% | 5/5/6 |
| AG | 9.40E-04 | −1.121 | 4.638 | 1.53% | 5/5/6 |
| HLLC | 9.20E-04 | −1.121 | 4.638 | 1.53% | 5/5/6 |
| LLF | 2.88E-03 | −1.082 | 4.638 | 3.49% | 9/11/12.5 |
| GLF | 2.91E-03 | −1.082 | 4.688 | 5.95% | 10/17/22 |

where the numerical flux is the only quantity varied. For Kovasznay flow, $n_x = 24$. For the Rayleigh–Taylor instability, a $128 \times 512$ mesh is used and the spike position is measured at $t_T = 2.5$. For the dam-break flow, a $200 \times 120$ mesh and $\rho_w/\rho_a = 100$ are used, with the surge-front position measured at $T = 3.54$, the last recorded time before the front reaches the end wall. For the standing wave, $n_x = 60$ and $A = 0.10$, and the departure of the period from the two-fluid linear prediction is reported. For the droplet splash, a $192^2$ mesh is used and the result is reported at $t = 1.5$. The interface thickness is defined as the median number of cells over which the density varies from 5% to 95% of the jump and is reported for the Rayleigh–Taylor, dam-break, and droplet-splash cases at the respective times specified above.

Table 18. Computational cost of one A-WENO stage for the dam-break configuration.

| | $200 \times 120$ | | $400 \times 240$ | | $800 \times 480$ | |
| --- | --- | --- | --- | --- | --- | --- |
| flux | CPU | GPU | CPU | GPU | CPU | GPU |
| EG | 52 | 49 | 262 | 64 | 686 | 59 |
| EG* | 431 | 77 | 1665 | 87 | 6291 | 112 |
| AG | 56 | 72 | 297 | 73 | 882 | 70 |
| HLLC | 82 | 84 | 319 | 71 | 1017 | 73 |
| LLF | 64 | 79 | 289 | 68 | 851 | 68 |
| GLF | 58 | 76 | 283 | 62 | 821 | 67 |

where the cost is measured in milliseconds and averaged over twenty stages. EG* denotes the exact Godunov flux with the interface switch disabled ($\varepsilon_J = 0$), so that a Riemann problem is solved at every face. The processor is an AMD Ryzen Threadripper PRO 3955WX, and the device is a single RTX 3090.

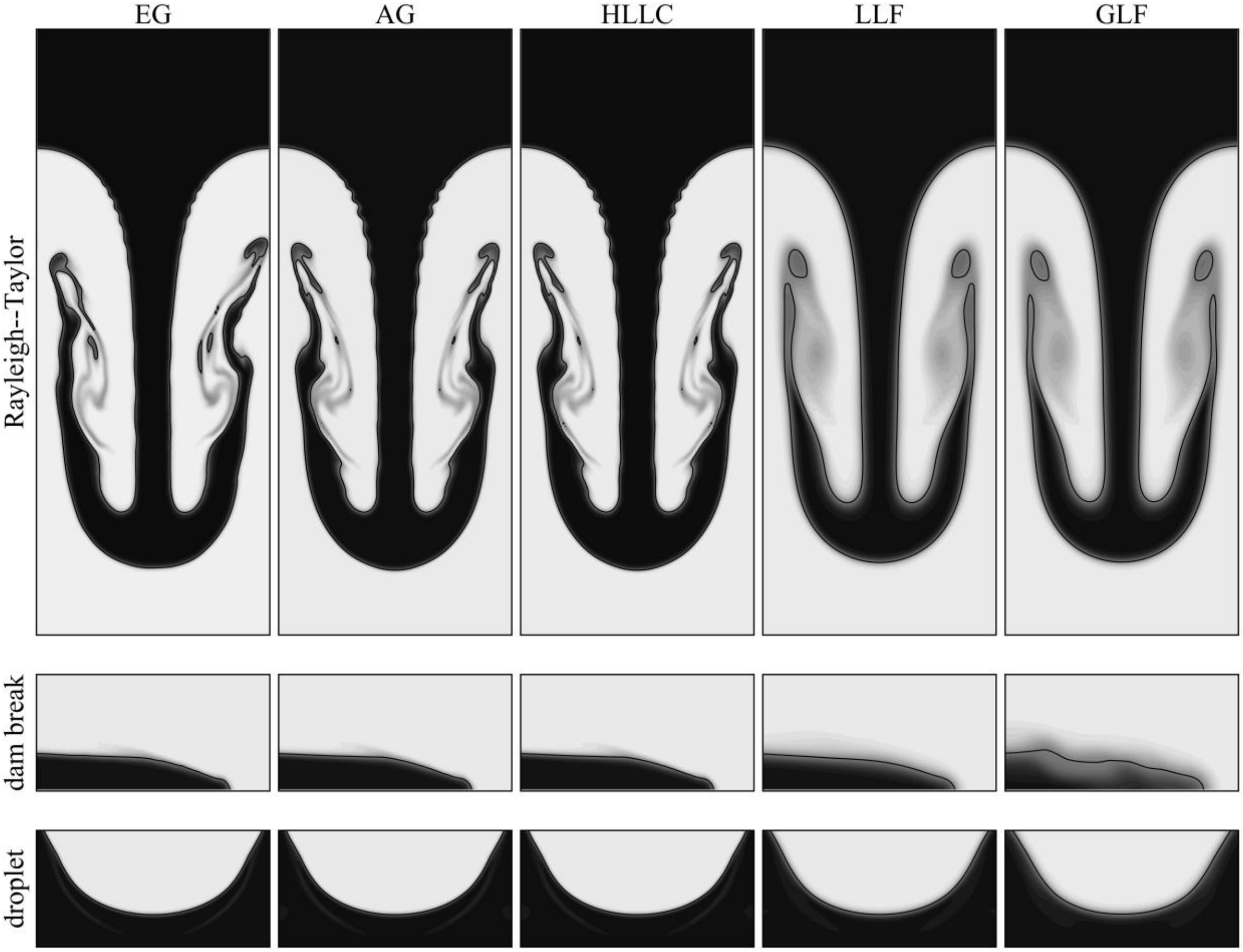

**Figure 16.** Density fields at the times of Table 17, with the five fluxes of Table 2 arranged by column: Rayleigh–Taylor instability on a $128 \times 512$ mesh at $t_T = 2.5$; dam-break surge tip on a $200 \times 120$ mesh at $T = 3.54$; and droplet-impact crater on a $192^2$ mesh at $t = 1.5$. The solid line denotes the mid-density contour. The results obtained with EG, AG, and HLLC are nearly indistinguishable, whereas the two Lax–Friedrichs fluxes broaden the interface and smear the roll-up filaments.

## 5. Conclusions

In this study, we developed Riemann solvers for the EDAC-based variable-density incompressible Navier–Stokes equations. By analytically solving the underlying Riemann problem, we constructed an exact solver that provides the Godunov flux for the hyperbolic subsystem. Several approximate solvers, including global and local Lax–Friedrichs and HLLC-type fluxes, were also considered as computationally less expensive alternatives. High-order spatial accuracy was obtained using the alternative WENO (A-WENO) formulation, together with a positivity-preserving limiter to prevent nonphysical negative densities and the resulting loss of hyperbolicity. The resulting schemes were verified across smooth, discontinuous, multidimensional, and two-phase benchmark problems.

The exact Riemann solution also provides a direct connection between EDAC and artificial compressibility (AC). Comparison of their intermediate states shows that, as $\mathrm{Ma} \rightarrow 0$, the differences vanish at integer orders determined by the mechanism driving the waves. For velocity-driven configurations, the normalized pressure and density differences scale as $O(\mathrm{Ma}^2)$, whereas the velocity and outer-wave-speed differences scale as $O(\mathrm{Ma})$. For pressure-driven configurations, the normalized differences in intermediate pressure and density scale as $O(\mathrm{Ma}^4)$, whereas those in intermediate velocity and outer wave speeds scale as $O(\mathrm{Ma}^2)$. The $O(\mathrm{Ma})$ normalized difference in wave speed reflects the distinct characteristic structures of the two systems and persists even though the pressure-advection term distinguishing EDAC from AC is $O(\mathrm{Ma}^2)$ in magnitude. Thus, the effect of this term cannot be inferred from its magnitude alone.

These asymptotic results translate directly to the numerical fluxes. When the same interface switch is applied to both formulations, the EDAC Godunov flux evaluated at the closed-form AC intermediate state closely approximates the exact EDAC Godunov flux at sufficiently small $\mathrm{Ma}$, while avoiding the nonlinear iteration required by the exact solver. The present tests indicate $\mathrm{Ma} \lesssim 0.05$ as a practical range for this approximation, whereas differences become increasingly visible as $\mathrm{Ma}$ approaches and exceeds 0.1. The exact solver therefore serves both as a reference for quantifying the AC-state approximation and as the appropriate flux when that approximation is no longer sufficiently accurate.

The distinction between EDAC and AC is particularly important for steady flows. In the Kovasznay problem, AC approaches a numerical steady state and converges under mesh refinement, whereas EDAC retains a mesh-independent steady-state discrepancy whose magnitude decreases approximately as $O(\mathrm{Ma}^2)$. At the same time, reducing $\mathrm{Ma}$ indefinitely is not necessarily beneficial: the AC solution exhibits a low-Mach conditioning penalty, while the Rayleigh–Taylor calculations show little change in the resolved large-scale dynamics over a finite range of $\mathrm{Ma}$ despite the increasing computational cost at smaller values. These results support choosing the artificial sound speed according to the required accuracy rather than simply maximizing it. They also support the strategy suggested in [17] of using EDAC during transient evolution and switching to AC as a steady solution is approached.

The multidimensional tests further demonstrate that the formulation remains robust for strongly deforming interfaces and large density ratios. In particular, the air–water dam-break problem was computed at $\rho_w/\rho_a = 1000$, while the standing-wave test reproduced the expected two-fluid dispersion and finite-amplitude behavior. The principal cost at large density ratio arises from the pseudo-acoustic time-step restriction: because the largest characteristic speed occurs in the light phase, increasing the density ratio substantially increases the number of time steps. This limitation originates in the pseudo-compressible pressure equation rather than in the Riemann solver itself.

Two limitations remain for immiscible two-phase applications. First, the positivity-preserving limiter guarantees positive density but does not enforce the bounds of the initial data, so density under- and overshoots may remain near interfaces. A maximum-principle-preserving limiter [58,59] provides a natural extension. Second, numerical diffusion in the density-transport equation progressively broadens material interfaces, limiting the accuracy of long-time immiscible-flow calculations. Possible remedies include explicit interface representations, such as level-set [60,61] or phase-field [62,63] methods, and anti-diffusive flux formulations [64,65]. A particularly compatible extension of the present framework is THINC interface sharpening [66,67], combined locally with WENO through a boundary-variation-diminishing criterion [68,69]. These developments are left for future work.

# Acknowledgement

This work is supported by the Office of Naval Research, Young Investigator Program (YIP), Grant No. N000142412604, and the National Science Foundation, Grant No. 2404369.

# References

[1] Boussinesq, J. (1903). Théorie analytique de la chaleur: mise en harmonie avec la thermodynamique et avec la théorie mécanique de la lumière (Vol. 2). Gauthier-Villars.

[2] Zeytounian, R. K. (2003). Joseph Boussinesq and his approximation: a contemporary view. Comptes Rendus Mecanique, 331(8), 575-586.

[3] Lee, H. G., & Kim, J. (2012). A comparison study of the Boussinesq and the variable density models on buoyancy-driven flows. Journal of Engineering Mathematics, 75(1), 15-27.

[4] Almagro, A., García-Villalba, M., & Flores, O. (2017). A numerical study of a variable-density low-speed turbulent mixing layer. Journal of Fluid Mechanics, 830, 569-601.

[5] Baltzer, J. R., & Livescu, D. (2020). Variable-density effects in incompressible non-buoyant shear-driven turbulent mixing layers. Journal of Fluid Mechanics, 900, A16.

[6] Popinet, S. (2009). An accurate adaptive solver for surface-tension-driven interfacial flows. Journal of Computational Physics, 228(16), 5838-5866.

[7] Wu, J., Popinet, S., & Deike, L. (2022). Revisiting wind wave growth with fully coupled direct numerical simulations. Journal of Fluid Mechanics, 951, A18.

[8] Scapin, N., Wu, J., Farrar, J. T., Chapron, B., Popinet, S., & Deike, L. (2025). Momentum fluxes in wind-forced breaking waves. Journal of Fluid Mechanics, 1009, A20.

[9] Guermond, J. L., & Salgado, A. (2009). A splitting method for incompressible flows with variable density based on a pressure Poisson equation. Journal of Computational Physics, 228(8), 2834-2846.

[10] Drikakis, D., & Rider, W. (2005). High-resolution methods for incompressible and low-speed flows. Berlin, Heidelberg: Springer Berlin Heidelberg.

[11] Zhou, Y. C., Zhao, S., Feig, M., & Wei, G. W. (2006). High order matched interface and boundary method for elliptic equations with discontinuous coefficients and singular sources. Journal of Computational Physics, 213(1), 1-30.

[12] Chorin, A. J. (1967). A numerical method for solving incompressible viscous flow problems. Journal of Computational Physics, 2(1), 12-26.

[13] Clausen, J. R. (2013). Entropically damped form of artificial compressibility for explicit simulation of incompressible flow. Physical Review E—Statistical, Nonlinear, and Soft Matter Physics, 87(1), 013309.

[14] Toutant, A. (2017). General and exact pressure evolution equation. Physics Letters A, 381(44), 3739-3742.

[15] Ansumali, S., Karlin, I. V., & Öttinger, H. C. (2005). Thermodynamic theory of incompressible hydrodynamics. Physical Review Letters, 94(8), 080602.

[16] Ohwada, T., & Asinari, P. (2010). Artificial compressibility method revisited: asymptotic numerical method for incompressible Navier–Stokes equations. Journal of Computational Physics, 229(5), 1698-1723.

[17] Jung, J., & Giometto, M. (2026). Consideration on the entropically-damped artificial-compressibility method. Computers & Fluids, 107301.

[18] Elsworth, D. T., & Toro, E. F. (1992). Riemann solvers for solving the incompressible Navier-Stokes equations using the artificial compressibility method. College of Aeronautics Report No. 9208, Cranfield Institute of Technology, Bedford, UK.

[19] Bassi, F., Crivellini, A., Di Pietro, D. A., & Rebay, S. (2006). An artificial compressibility flux for the discontinuous Galerkin solution of the incompressible Navier–Stokes equations. Journal of Computational Physics, 218(2), 794-815.

[20] Bassi, F., Massa, F., Botti, L., & Colombo, A. (2018). Artificial compressibility Godunov fluxes for variable density incompressible flows. Computers & Fluids, 169, 186-200.

[21] Roe, P. L. (1981). Approximate Riemann solvers, parameter vectors, and difference schemes. Journal of Computational Physics, 43(2), 357-372.

[22] Roe, P. L. (1981). The use of the Riemann problem in finite difference schemes. In W. C. Reynolds & R. W. MacCormack (Eds.), Seventh International Conference on Numerical Methods in Fluid Dynamics, Lecture Notes in Physics, vol. 141 (pp. 354-359). Springer, Berlin.

[23] Roe, P. L., & Pike, J. (1984). Efficient construction and utilisation of approximate Riemann solutions. In R. Glowinski & J.-L. Lions (Eds.), Computing Methods in Applied Sciences and Engineering VI (pp. 499-518). North-Holland, Amsterdam.

[24] Roe, P. L. (1986). Characteristic-based schemes for the Euler equations. Annual Review of Fluid Mechanics, 18, 337-365.

[25] Qian, L., Causon, D. M., Mingham, C. G., & Ingram, D. M. (2006). A free-surface capturing method for two fluid flows with moving bodies. Proceedings of the Royal Society A: Mathematical, Physical and Engineering Sciences, 462(2065), 21-42.

[26] Kelecy, F. J., & Pletcher, R. H. (1997). The development of a free surface capturing approach for multidimensional free surface flows in closed containers. Journal of Computational Physics, 138(2), 939-980.

[27] Leakey, S., Glenis, V., & Hewett, C. J. (2022). A novel Godunov-type scheme for free-surface flows with artificial compressibility. Computer Methods in Applied Mechanics and Engineering, 393, 114763.

[28] Vermeire, B. C., Loppi, N. A., & Vincent, P. E. (2019). Optimal Runge–Kutta schemes for pseudo time-stepping with high-order unstructured methods. Journal of Computational Physics, 383, 55-71.

[29] Breuer, M., & Hänel, D. (1993). A dual time-stepping method for 3-D, viscous, incompressible vortex flows. Computers & Fluids, 22(4-5), 467-484.

[30] Ramachandran, P., & Puri, K. (2019). Entropically damped artificial compressibility for SPH. Computers & Fluids, 179, 579-594.

[31] Vermeire, B. C. (2024). High-order implicit large eddy simulation using entropically damped artificial compressibility. Computers & Fluids, 268, 106065.

[32] Chen, L. W., Liu, Y. L., Tian, Z. L., Hao, Q. H., & Kong, Q. (2025). Discontinuous Galerkin method for incompressible viscous flow based on the entropically damped artificial compressibility. Computers & Fluids, 106684.

[33] Singh, A., Sbalzarini, I. F., & Obeidat, A. (2023). Entropically damped artificial compressibility for the discretization corrected particle strength exchange method in incompressible fluid mechanics. Computers & Fluids, 267, 106074.

[34] Trojak, W., Vadlamani, N. R., Tyacke, J., Witherden, F. D., & Jameson, A. (2022). Artificial compressibility approaches in flux reconstruction for incompressible viscous flow simulations. Computers & Fluids, 247, 105634.

[35] Bolduc, M. P., Ghoreishi, R., & Vermeire, B. C. (2023). A high-order entropically-damped artificial compressibility approach on moving and deforming domains. Computers & Fluids, 257, 105839.

[36] Kajzer, A., & Pozorski, J. (2018). Application of the entropically damped artificial compressibility model to direct numerical simulation of turbulent channel flow. Computers & Mathematics with Applications, 76(5), 997-1013.

[37] Chola, K., & Shintake, T. (2021). Generalized entropically damped artificial compressibility for weakly compressible SPH. Computers & Fluids, 229, 105093.

[38] Jung, J., & Giometto, M. (2026). A general formulation for pseudo-compressibility methods for the simulation of fluid flow. Computers & Fluids, 317, 107174.

[39] Deconinck, H., Roe, P. L., & Struijs, R. (1993). A multidimensional generalization of Roe's flux difference splitter for the Euler equations. Computers & Fluids, 22(2-3), 215-222.

[40] Rumsey, C., van Leer, B., & Roe, P. L. (1993). A multidimensional flux function with applications to the Euler and Navier-Stokes equations. Journal of Computational Physics, 105(2), 306-323.

[41] Toro, E. F. (2013). Riemann solvers and numerical methods for fluid dynamics: a practical introduction. Springer Science & Business Media.

[42] Jiang, G. S., & Shu, C. W. (1996). Efficient implementation of weighted ENO schemes. Journal of Computational Physics, 126(1), 202-228.

[43] Jiang, Y., Shu, C. W., & Zhang, M. (2013). An alternative formulation of finite difference weighted ENO schemes with Lax–Wendroff time discretization for conservation laws. SIAM Journal on Scientific Computing, 35(2), A1137-A1160.

[44] Chu, S., Kurganov, A., & Xin, R. (2025). New more efficient A-WENO schemes. Journal of Scientific Computing, 104(2), 53.

[45] Hajipour, M., Jajarmi, A., Malek, A., & Baleanu, D. (2018). Positivity-preserving sixth-order implicit finite difference weighted essentially non-oscillatory scheme for the nonlinear heat equation. Applied Mathematics and Computation, 325, 146-158.

[46] Gottlieb, S., & Shu, C. W. (1998). Total variation diminishing Runge-Kutta schemes. Mathematics of Computation, 67(221), 73-85.

[47] Zhang, X., & Shu, C. W. (2012). Positivity-preserving high order finite difference WENO schemes for compressible Euler equations. Journal of Computational Physics, 231(5), 2245-2258.

[48] Hu, X. Y., Adams, N. A., & Shu, C. W. (2013). Positivity-preserving method for high-order conservative schemes solving compressible Euler equations. Journal of Computational Physics, 242, 169-180.

[49] Titarev, V. A., & Toro, E. F. (2004). Finite-volume WENO schemes for three-dimensional conservation laws. Journal of Computational Physics, 201(1), 238-260.

[50] Buchmüller, P., & Helzel, C. (2014). Improved accuracy of high-order WENO finite volume methods on Cartesian grids. Journal of Scientific Computing, 61(2), 343-368.

[51] Kovasznay, L. I. G. (1948, January). Laminar flow behind a two-dimensional grid. In Mathematical Proceedings of the Cambridge Philosophical Society (Vol. 44, No. 1, pp. 58-62). Cambridge University Press.

[52] Tryggvason, G. (1988). Numerical simulations of the Rayleigh-Taylor instability. Journal of Computational Physics, 75(2), 253-282.

[53] Martin, J. C., & Moyce, W. J. (1952). Part IV. An experimental study of the collapse of liquid columns on a rigid horizontal plane. Philosophical Transactions of the Royal Society of London. Series A, Mathematical and Physical Sciences, 244(882), 312-324.

[54] Bhat, S., & Mandal, J. C. (2019). Contact preserving Riemann solver for incompressible two-phase flows. Journal of Computational Physics, 379, 173-191.

[55] Tadjbakhsh, I., & Keller, J. B. (1960). Standing surface waves of finite amplitude. Journal of Fluid Mechanics, 8(3), 442-451.

[56] Raad, P. E., Chen, S., & Johnson, D. B. (1995). The introduction of micro cells to treat pressure in free surface fluid flow problems. Journal of Fluids Engineering, 117(4), 683-690.

[57] Puckett, E. G., Almgren, A. S., Bell, J. B., Marcus, D. L., & Rider, W. J. (1997). A high-order projection method for tracking fluid interfaces in variable density incompressible flows. Journal of Computational Physics, 130(2), 269-282.

[58] Zhang, X., & Shu, C.-W. (2010). On maximum-principle-satisfying high order schemes for scalar conservation laws. Journal of Computational Physics, 229(9), 3091-3120.

[59] Xu, Z. (2014). Parametrized maximum principle preserving flux limiters for high order schemes solving hyperbolic conservation laws: one-dimensional scalar problem. Mathematics of Computation, 83(289), 2213-2238.

[60] Balcázar, N., Lehmkuhl, O., Jofre, L., Rigola, J., & Oliva, A. (2016). A coupled volume-of-fluid/level-set method for simulation of two-phase flows on unstructured meshes. Computers & Fluids, 124, 12-29.

[61] Olsson, E., & Kreiss, G. (2005). A conservative level set method for two phase flow. Journal of Computational Physics, 210(1), 225-246.

[62] Xie, Y., Wodo, O., & Ganapathysubramanian, B. (2016). Incompressible two-phase flow: Diffuse interface approach for large density ratios, grid resolution study, and 3D patterned substrate wetting problem. Computers & Fluids, 141, 223-234.

[63] Shah, A., & Yuan, L. (2011). Numerical solution of a phase field model for incompressible two-phase flows based on artificial compressibility. Computers & Fluids, 42(1), 54-61.

[64] Xu, Z., & Shu, C. W. (2005). Anti-diffusive flux corrections for high order finite difference WENO schemes. Journal of Computational Physics, 205(2), 458-485.

[65] So, K. K., Hu, X. Y., & Adams, N. A. (2011). Anti-diffusion method for interface steepening in two-phase incompressible flow. Journal of Computational Physics, 230(13), 5155-5177.

[66] Xiao, F., Honma, Y., & Kono, T. (2005). A simple algebraic interface capturing scheme using hyperbolic tangent function. International Journal for Numerical Methods in Fluids, 48(9), 1023-1040.

[67] Xiao, F., Ii, S., & Chen, C. (2011). Revisit to the THINC scheme: A simple algebraic VOF algorithm. Journal of Computational Physics, 230(19), 7086-7092.

[68] Sun, Z., Inaba, S., & Xiao, F. (2016). Boundary variation diminishing (BVD) reconstruction: A new approach to improve Godunov schemes. Journal of Computational Physics, 322, 309-325.

[69] Deng, X., Inaba, S., Xie, B., Shyue, K.-M., & Xiao, F. (2018). High fidelity discontinuity-resolving reconstruction for compressible multiphase flows with moving interfaces. Journal of Computational Physics, 371, 945-966.

# A. Mesh dependence of the two-phase examples

The three two-phase examples of Sects. 4.5, 4.6, and 4.8 are reported in the main text at the finest resolution considered. Each case was also computed on a sequence of successively coarser meshes, with the grid spacing doubled at each level (Table 19), to distinguish resolution-dependent features from those that remain insensitive to mesh refinement.

Table 19. Meshes used for the two-phase examples.

| | mesh | | | |
| --- | --- | --- | --- | --- |
| Rayleigh–Taylor (Sect. 4.5) | $64 \times 256$ | $128 \times 512$ | $256 \times 1024$ | $512 \times 2048$ |
| dam break (Sect. 4.6) ‡ | $100 \times 60$ | $200 \times 120$ | $400 \times 240$ | $800 \times 480$ |
| droplet splash (Sect. 4.8) | $96^2$ | $192^2$ | $384^2$ † | $768^2$ |

where † indicates that the droplet-impact calculation on the $384^2$ mesh did not complete; see the final part of this appendix. ‡ indicates that the dam-break mesh-refinement sequence was computed at the air–water density ratio $\rho_w/\rho_a = 1000$ used in Sect. 4.6; the corresponding sequence at $\rho_w/\rho_a = 100$ is used there only for the comparison in Fig. 13.

## A.1 Convergence of the tracked interface positions

The interface position converges under mesh refinement and is therefore used as the primary diagnostic for the three benchmark problems. Fig. 17 tracks one representative interface position for each case—the principal quantity predicted by the corresponding benchmark—as a function of the cell size, with the error defined relative to the value obtained on the finest mesh. The dashed line denotes $y = \Delta x$. In all three cases, the interface position is determined as the first cell at which $\rho$ crosses the mean of the two phase densities and is therefore quantized by the mesh. Consequently, interface locations obtained on two different meshes cannot be expected to agree to substantially better than one cell, even when the underlying flow is well converged.

The differences from the finest-mesh values are approximately one cell on the coarsest meshes, reaching 1.94 cells for the Rayleigh–Taylor instability, 1.19 cells for the dam break, and 0.81 cells for the droplet splash. These differences decrease to one quarter of a cell or less at resolutions of $256 \times 1024$, $400 \times 240$, and $192^2$, respectively (Table 20). At these resolutions, the tracked interface positions agree with their finest-mesh counterparts to within the resolution limit of the diagnostic. For the same reason, no convergence rate is fitted to these data, since such a rate would primarily reflect the grid quantization of the measured interface position rather than the formal accuracy of the numerical scheme.

The density extrema behave differently. The interface under- and overshoots increase under refinement, reaching 9% of the light-fluid density in the Rayleigh–Taylor case and 64% of the gas density in the dam-break case on the finest meshes. This behavior is associated with the prescribed interface thickness, which decreases proportionally with mesh spacing: $2\Delta y$ for the Rayleigh–Taylor instability and $1.5\Delta x$ for the dam-break and droplet-splash cases.

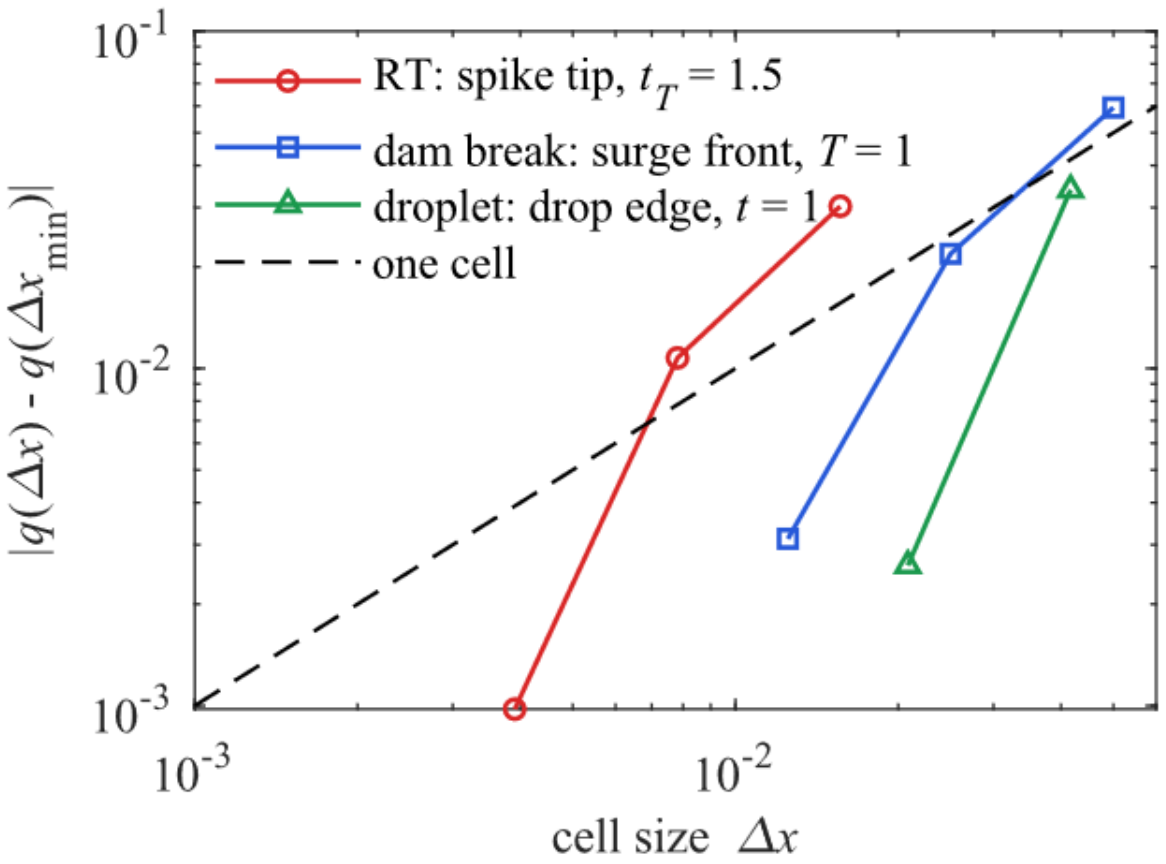

**Figure 17.** Difference between a representative interface position and its finest-mesh value as a function of cell size. Rayleigh–Taylor: spike-tip position at $t_T = 1.5$; dam break: surge-front position at $T = 1$; droplet: leading edge of the drop at $t = 1$. The dashed line denotes a difference of one cell.

Table 20. Mesh-refinement results for the tracked interface positions.

| case | scalar | $\lvert q - q_{\text{fine}} \rvert$ in cells | | | | converged from |
| --- | --- | --- | --- | --- | --- | --- |
| | | 1st | 2nd | 3rd | 4th | |
| Rayleigh–Taylor | spike tip at $t_T = 1.5$ | 1.94 | 1.38 | 0.25 | 0 | $256 \times 1024$ |
| dam break | surge front at $T = 1$ | 1.19 | 0.87 | 0.25 | 0 | $400 \times 240$ |
| droplet splash | drop edge, $t = 1$ | 0.81 | 0.12 | — | 0 | $192^2$ |

where the difference from the finest-mesh value is expressed in cells for each mesh in the refinement sequence. The last column gives the coarsest mesh for which the difference is no greater than one quarter of a cell, taken here as the resolution at which the diagnostic is considered converged.

## A.2 Effect of mesh refinement on the resolved flow structures

Figures 18–20 show the density field at the final time of each computation on every mesh. The large-scale flow structure is essentially unchanged under refinement. In the Rayleigh–Taylor case, the mushroom cap and its width, the penetration depth of the spike, and the height of the bubble are similar on all meshes. Likewise, in the dam-break case, the advancing wedge along the bed and its run-up on the downstream wall remain nearly unchanged.

Mesh refinement primarily affects the interface thickness and the small-scale interfacial structures. Because the prescribed interface thickness scales with the cell size, the interface becomes progressively sharper under refinement. In the Rayleigh–Taylor case, refinement also resolves increasingly fine Kelvin–Helmholtz structures along the shoulders of the descending spike. On the $64 \times 256$ mesh, the roll-up appears as a single diffuse vortex, whereas on the $512 \times 2048$ mesh, each vortex completes more than two turns and the entrained filament of light fluid becomes clearly distinguishable.

This behavior also explains why the spike-tip position in Fig. 17 converges cleanly at $t_T = 1.5$ but not at $t_T = 2.5$. At the later time, the spike tip becomes embedded in the Kelvin–Helmholtz roll-up, whose fine-scale structure does not converge over the range of meshes considered. Refinement therefore does not simply provide a more accurate representation of a fixed interfacial structure; instead, it permits progressively smaller-scale structures to develop. In contrast, the dam-break problem exhibits no comparable small-scale interfacial instability, and the density fields differ primarily in the thickness of the captured interface.

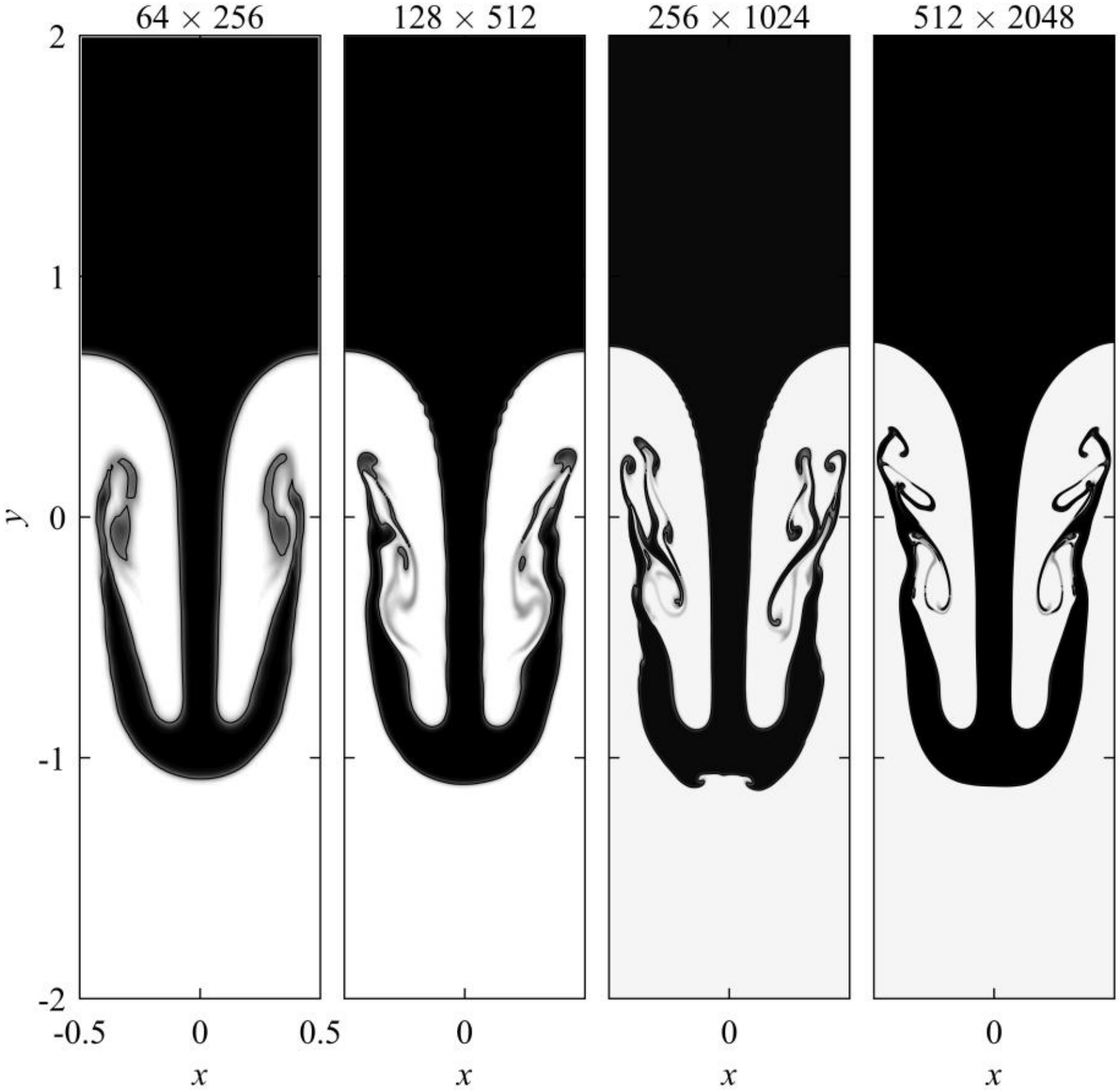

**Figure 18.** Rayleigh–Taylor instability at $t_T = 2.5$ on each mesh in the refinement sequence.

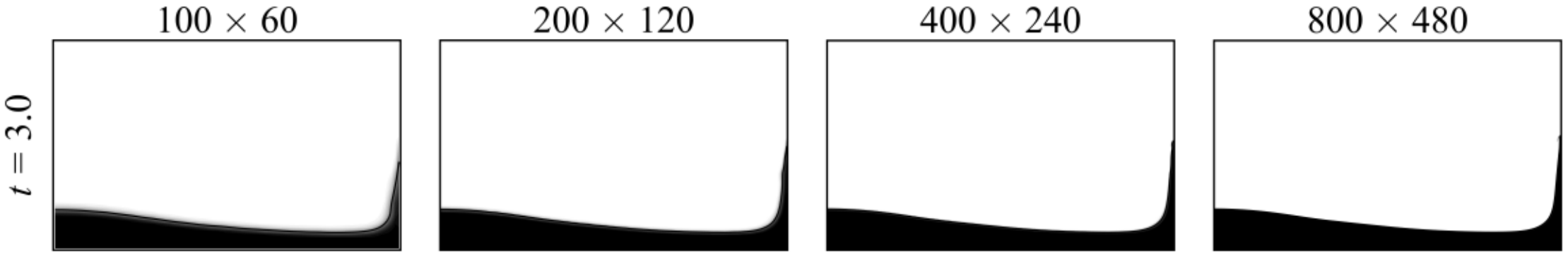

**Figure 19.** Dam-break flow at $\rho_w/\rho_a = 1000$ and $T = 4.24$ on each mesh in the refinement sequence.

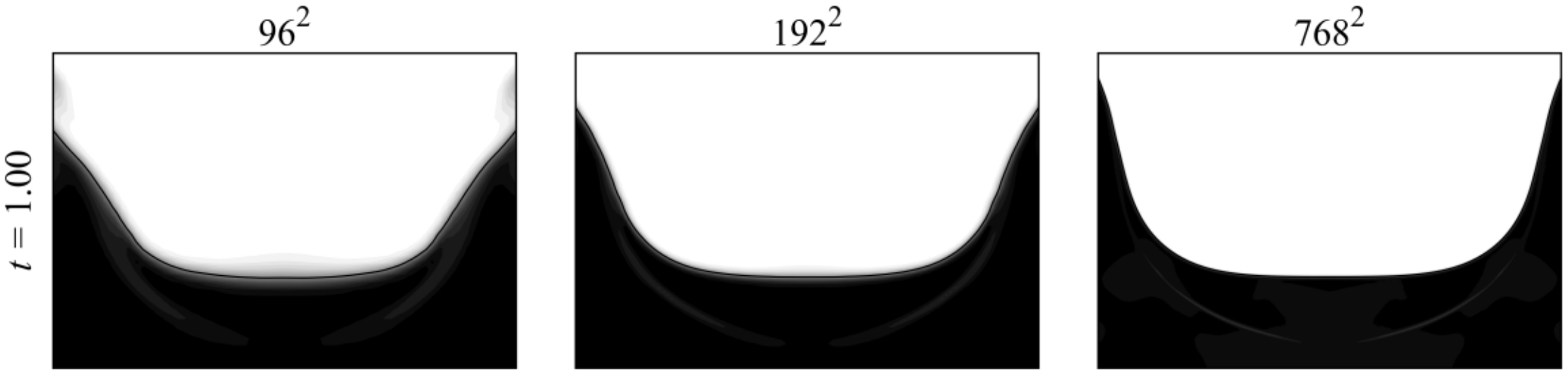

**Figure 20.** Droplet splash at $t = 1$ on each mesh for which the computation completed.

## A.3 Loss of pressure admissibility under mesh refinement

The droplet-impact calculation of Sect. 4.8 did not complete on the $384 \times 384$ mesh. The admissibility check detected violations of $p + \rho_o c_o^2 > 0$ at two locations in the full state array, including ghost cells. At the first location where a violation was detected, the pressure reached $-135.6$, below the admissibility limit $p = -\rho_o c_o^2 = -100$, while the density remained positive at $1.5463 \times 10^{-2}$. Thus, the loss of admissibility was attributable solely to the pressure.

This behavior is associated with the weakly damped pseudo-acoustic dynamics in the light phase. For the present density ratio and $a_o = \rho_o c_o^2 = 100$, the pseudo-acoustic speed in the gas is approximately 100, so that an acoustic disturbance traverses the $4D$-wide domain in approximately 0.04 time units. These disturbances are damped only by the pressure-diffusion term, with $\nu_p = 10^{-3}$. As the mesh is refined, the numerical dissipation acting on these pressure oscillations is reduced, allowing larger oscillations to persist and, in this case, eventually drive the pressure below the admissibility limit. This test also has the smallest admissibility margin among the three two-phase examples because $c_o = 10$, corresponding to $a_o = 100$, whereas $a_o = 625$ is used in the other two cases.

This failure should not, however, be interpreted as a resolution limit of the formulation. The behavior is not monotonic with mesh refinement: the $768 \times 768$ calculation completes successfully despite reaching a lower minimum density of $9.0 \times 10^{-3}$. The failure at $384 \times 384$ is therefore a threshold-crossing event associated with the pressure admissibility condition rather than a systematic loss of robustness under refinement.

A further implementation issue is worth noting. In numerical environments where the square root of a negative real argument is automatically promoted to a complex value, violation of $p + \rho_o c_o^2 > 0$ may propagate complex values through the numerical solution without immediately terminating the computation. The GPU implementation used here instead terminates when this operation is encountered, making the violation explicit. Implementations of the present formulation, particularly at small $\rho_o c_o^2$, should therefore monitor the admissibility condition $p + \rho_o c_o^2 > 0$ directly rather than infer admissibility from the absence of numerical failure.